\documentclass[aps,reprint,prb,citeautoscript,superscriptaddress,amsmath,amssymb]{revtex4-2}
\usepackage{graphicx}
\usepackage{dcolumn}
\usepackage{bm}
\usepackage[version=4]{mhchem}
\usepackage[T1]{fontenc}
\usepackage[utf8]{inputenc}
\usepackage{multirow}
\usepackage{booktabs}
\usepackage{array}
\usepackage{tabularx}

\usepackage{xcolor}

\usepackage[normalem]{ulem}

\usepackage[percent]{overpic}

\usepackage{hyperref}  

\begin{document}

\title{Chirality without polarity: symmetry-driven second-order optical responses between penta-B$_2$P polymorphs}

\date{\today}

\author{J. W. González}
\altaffiliation{Corresponding author}
\email{jhon.gonzalez@uantof.cl}
\affiliation{Departamento de Física, Universidad de Antofagasta, Av. Angamos 601, Casilla 170, Antofagasta, Chile}

\author{M. Pacheco}
\affiliation{Departamento de Física, Universidad Técnica Federico Santa María, Av. España 1680, Casilla 110V, Valparaíso, Chile}

\author{J. D. Correa}
\altaffiliation{Corresponding author}
\email{jcorrea@udemedellin.edu.co}
\affiliation{Instituto de Ciencias Básicas, Facultad de Ingenierías, Universidad de Medellín, Medellín, Colombia}

\begin{abstract}

Stacking a pentagonal B$_2$P motif into three dimensions yields two
nearly degenerate bulk polymorphs with the same local bonding but different
long-range symmetry: chiral $P4_12_12$ and centrosymmetric $P2_1/c$. Both are
semiconductors that transform near 20~GPa into a denser metallic phase,
and a large kinetic barrier keeps the chiral phase metastable beyond its
stability field. Although their space groups differ, the presence or absence of inversion decides the second-order
optical response. The shift current and second-harmonic generation vanish in
$P2_1/c$, whereas the nonpolar 422 point group of $P4_12_12$ leaves an
independent component of each tensor. The shift current reaches
$-25.3~\mu$A/V$^2$, and the Kleinman-forbidden susceptibility reaches
510~pm/V through a two-photon resonance below the direct gap. Circularly
polarized light at normal incidence on the $c$ face drives an injection
current along $c$, where the shift current vanishes. All responses arise
from handedness alone, without a polar axis, and reverse sign between
enantiomorphs, so helicity-resolved photocurrent along $c$ and phase-sensitive
SHG can map handedness domains directly.

\end{abstract}
\maketitle

\section{Introduction}

The structure-property relationships in crystals are generally rationalized in terms of local coordination and chemical bonding. However, many physical responses are selected not locally but by the symmetry of the crystal as a whole. Disentangling the two is difficult because changes in space-group symmetry almost always accompany changes in local bonding. Second-order nonlinear optics offers a direct test. The electric-dipole shift current, one of the intrinsic mechanisms of the bulk photovoltaic effect, generates a dc photocurrent under illumination \cite{sipe2000second,young2012first,cook2017design}, and inversion symmetry forces the corresponding third-rank conductivity tensor to vanish identically. The response is therefore switched entirely by a global symmetry operation, while the point group determines which components survive. Chirality adds another constraint. A chiral crystal contains only proper symmetry operations, with no inversion, mirror, or rotoinversion, yet chirality does not imply polarity: chiral point groups such as $422$ admit no polar axis. Most of the literature on shift current addresses polar and ferroelectric materials \cite{tan2016shift}, where the response is naturally associated with a spontaneous polarization, and only a few studies address chiral crystals \cite{zhang2019strong}. In contrast, in a nonpolar chiral crystal, the shift current can originate solely from structural handedness. A useful test case is therefore a system in which the same local motif supports both chiral and centrosymmetric long-range order. In such a pair, the shift current acts as an on-off probe: inversion switches it off, while chirality selects both its tensor form and its sign upon exchanging enantiomorphs.

The $\text{B–P}$ system is a good candidate for such a test, because its covalent bonding accommodates distinct symmetry environments and bonding topologies in closely related structural phases. Under ambient conditions, cubic boron phosphide ($c\text{-BP}$) crystallizes in the zincblende lattice (space group $F\bar{4}3m$) with $sp^3$ tetrahedral bonding \cite{popper1957boron,kumashiro1984crystal} and an indirect band gap of about 2~eV \cite{solozhenko2022}, and it is predicted to remain the most stable structure of BP up to approximately 113~GPa \cite{zhang2015pressure}. Theoretical work extends this polymorphic landscape to hexagonal $w\text{-BP}$ (space group $P6_3mc$) and rhombohedral $rh\text{-BP}$ (space group $R3m$) \cite{solozhenko2022,wu2025}, andicosahedral subphosphide $\text{B}_{12}\text{P}_2$ (space group $R\bar{3}m$) forms after thermal decomposition \cite{yang2025,wu2025}. Moving beyond standard $1:1$ bulk frameworks toward low-dimensional configurations reveals non-traditional coordination networks \cite{cheng2022prediction}, exemplified by dynamically stable Cairo-type 2D $\text{penta-BP}_2$ sheets built from planar pentagonal units \cite{wen2022theoretical}.

These low-dimensional boron phosphide architectures show that structural topology and dimensional confinement can control optical and electronic properties, independently of conventional tetrahedral coordination \cite{wu2025}. The nonlinear optical (NLO) response of reduced-dimensional $\text{B–P}$ systems is also sensitive to structure; for example, the third-harmonic generation of boron phosphide nanotubes is tunable by an external magnetic field \cite{chegel2025linear}. These studies concern nanostructures \cite{wu2025}. Pentagonal $\text{B–P}$ networks have not been extended into fully three-dimensional periodic frameworks, where local coordination and macroscopic symmetry could be separated.

\begin{figure*}[!]
    \centering
    \includegraphics[width=0.95\textwidth]{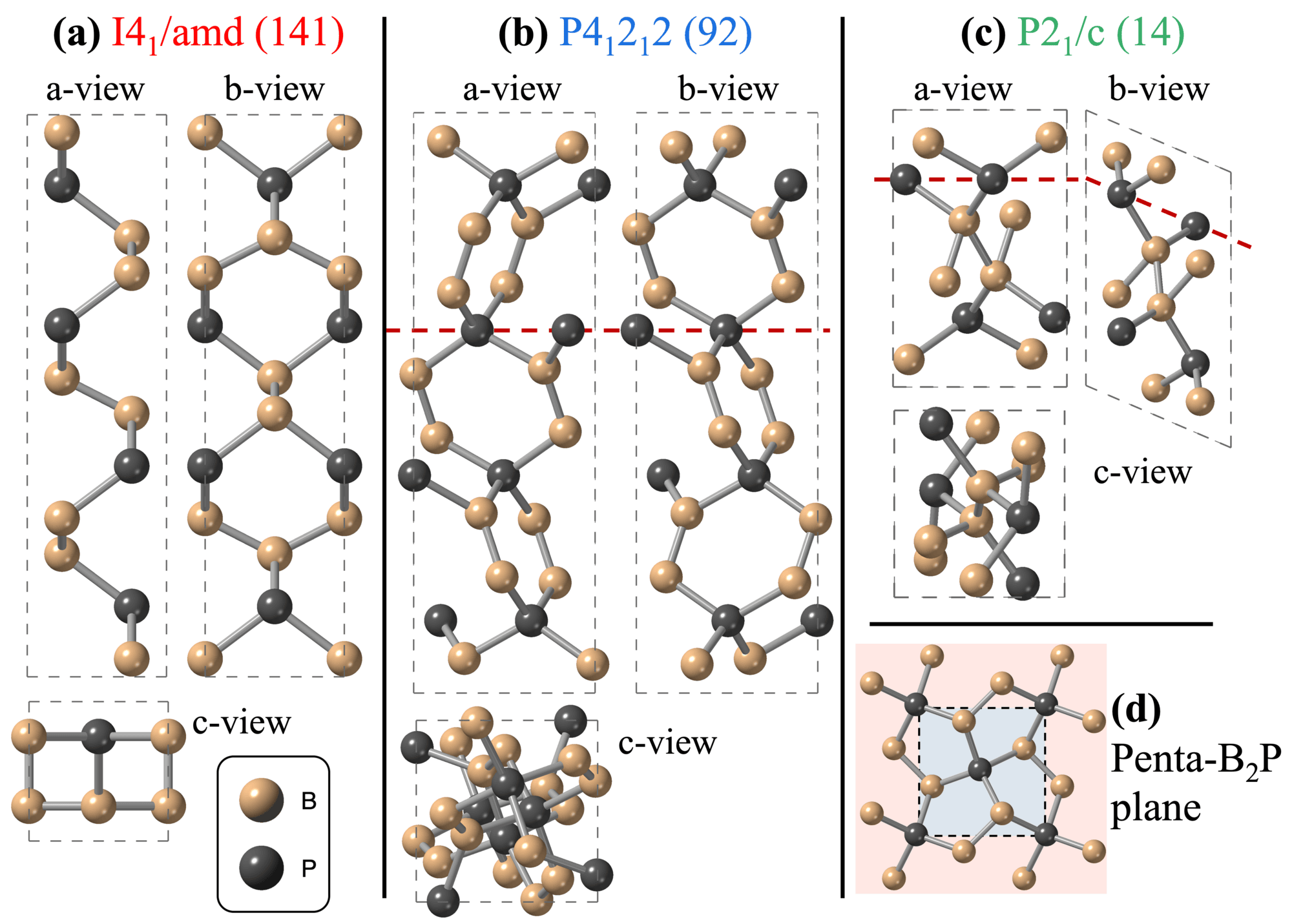}
    \caption{Crystal structures of the investigated bulk B$_2$P polymorphs.
   \textbf{ (a)} Tetragonal $I4_1/amd$ (No. 141) phase in a $1\times 1 \times 2$ supercell viewed along the $a$, $b$, and $c$ crystallographic directions.
   \textbf{ (b)} Chiral tetragonal $P4_1 2_1 2$ (No. 92) phase constructed from a penta-B$_2$P-derived structural motif.
    \textbf{(c)} Centrosymmetric monoclinic $P2_1/c$ (No. 14) phase constructed from the same local motif but with a different long-range arrangement.
    \textbf{(d)} Pentagonal B$_2$P motif used as the structural reference for phases (b) and (c).
    Brown and black spheres represent B and P atoms, respectively. Gray dashed lines indicate the crystallographic unit cells, while red dashed lines highlight the relative arrangement of the pentagonal motifs.}
    \label{fig:structures}
\end{figure*}

Here, we construct three-dimensional $\text{B}_2\text{P}$ polymorphs from a compositionally adapted pentagonal motif stacked into distinct global symmetries: a centrosymmetric $P2_1/c$ phase and a nonpolar chiral $P4_12_12$ phase with nearly identical local bonding and energetics. While inversion symmetry suppresses the shift current in $P2_1/c$, the nonpolar $422$ point group of $P4_12_12$ allows a symmetry-selected bulk photocurrent, a large resonant second-harmonic generation (SHG) response, and a circular photogalvanic effect (CPGE) along the $c$ axis, all governed by structural handedness.

\section{Computational Details}

Calculations are performed with {\sc Quantum ESPRESSO} v7.4
\cite{giannozzi2009quantum,giannozzi2017advanced} using the PBE generalized gradient approximation \cite{pbe1996}. Pseudopotentials are taken from the
Standard Solid State Pseudopotentials library (SSSP PBE Efficiency v2.0)
\cite{prandini2018precision}. Kinetic energy cutoffs of
80~Ry for the wave functions and 800~Ry for the charge density are used
throughout, with the ratio of ten accommodating the augmentation charges of
the PAW and ultrasoft datasets. Both values lie above those recommended by
the SSSP efficiency protocol, which targets a convergence level appropriate
for absolute energies and equilibrium volumes. The present thermodynamic
analysis instead relies on enthalpy differences below 1~meV / atom between the
two penta-derived polymorphs and on transition pressures extracted from the
stress tensor, which converges more slowly with the cutoff than the total energy. 

Brillouin zone integrations use $ \Gamma$-centered Monkhorst-Pack meshes with a
spacing of $0.02\times2\pi$/\AA{}, corresponding to
$16\times16\times4$, $12\times12\times4$, and $13\times12\times8$ meshes for
the $I4_1/amd$, $P4_1 2_1 2$, and $P2_1/c$ cells respectively, together with
Marzari-Vanderbilt cold smearing of 0.001~Ry (0.014~eV)
\cite{marzari1999thermal} applied uniformly to all three phases so that
their energies are compared on the same footing. The structures are optimized
with the BFGS algorithm, relaxing the atomic positions and all degrees 
of freedom of cells without symmetry constraints, until the energy changes by less
than $10^{-5}$~Ry, the residual forces fall below $10^{-4}$~Ry / bohr, and the
pressure deviates from its target by less than 0.3~kbar. Because the
plane-wave basis is defined for the starting cell, every variable-cell
relaxation is followed by a self-consistent calculation at the relaxed
geometry, which removes the residual Pulay contribution associated with the
volume changes encountered under compression. The space group of each
optimized structure is verified a posteriori with \textsc{spglib}
\cite{togo2018spglib}. We assess dynamical stability from phonon dispersions computed with \textsc{phonopy} \cite{togo2023implementation} for $2\times2\times2$ supercells of each relaxed polymorph, and the finite-temperature stability of the chiral phase with ab initio molecular dynamics; both are reported in the Supplemental Material.

We compute the minimum-enthalpy pathways between $P4_12_12$ and $I4_1/amd$ with the generalized solid-state nudged elastic band (SS-NEB) method \cite{sheppard2012generalized}, as implemented in the TSASE package \cite{tsase} and coupled to \textsc{Quantum ESPRESSO}  through ASE \cite{larsen2017atomic}. Atomic positions and lattice vectors are optimized together, so the band follows changes in cell shape and volume, and the enthalpy $H=E+PV$ is minimized along the path at fixed hydrostatic pressures of 15, 20, and 25~GPa. Both end points are first relaxed at each pressure with the same atom order in a common 24-atom (B$_{16}$P$_8$) cell. The band has seven images. At 15~GPa, the five intermediate images are generated by linear interpolation of the atomic and cell coordinates; at 20 and 25~GPa, they start from the converged 15~GPa path, keeping the fractional coordinates and mapping the cell onto the new endpoints. The images are coupled with springs of 5~eV/\AA$^2$, and the band is optimized with the FIRE algorithm, using the improved tangent and no climbing image, until the NEB force in every image falls below 0.05~eV/\AA, which is reached at all three pressures. We use PBE, cutoffs of 80 and 800~Ry, a $4\times4\times2$ Monkhorst-Pack mesh, and Fermi-Dirac smearing of 0.005~Ry.

We calculate the shift current and  second-order  susceptibility using the length-gauge implementation of the \textsc{GPAW} code (version 26.11.0) \cite{mortensen2005real,enkovaara2010electronic}, on the relaxed PBE geometries described above. Within the projector augmented-wave (PAW) method, we expand the wave functions in plane waves with a kinetic energy cutoff of 800~eV. We converge the ground state on a $\Gamma$-centered $12\times12\times4$ Monkhorst-Pack grid, and then evaluate the PBE eigenstates and optical matrix elements, including occupied and unoccupied bands, on a denser $30\times30\times10$ grid. Because PBE underestimates band gaps, the conduction-band energies are rigidly raised by a scissor operator $\Delta$ \cite{nastos2005scissors}, whose value we take from band-structure calculations with the HSE06 hybrid functional \cite{heyd2003hybrid,krukau2006influence} at the same geometry. We use $\Delta=0.48$~eV, the HSE06 correction of the minimum direct gap at $\Gamma$, rather than the correction of the indirect gap (0.39~eV), because only vertical transitions enter the second-order responses and their onset is set by the direct gap (Table~\ref{tab:S3}). Within this scheme, the shift-current spectrum shifts rigidly by $\Delta$ with unchanged amplitude, while the SHG features shift by $\Delta/2$ ($2\omega$ resonances) or $\Delta$ ($\omega$ resonances) and change in magnitude \cite{nastos2005scissors}. The SHG spectra use a broadening $\eta=0.05$~eV. With the same matrix elements and scissor, we compute the linear dielectric tensor, the Glass coefficient of the shift current, and the circular injection tensor that governs the CPGE \cite{sipe2000second}; their definitions are given in Sec.~\ref{sec:SI_nlo} of the Supplemental Material.

\section{Results}

\subsection{Structural Characterization of Bulk B$_2$P  Polymorphs}
Boron phosphide is conventionally known in 1:1 BP stoichiometry, with
the zincblende structure representing its characteristic bulk phase
\cite{popper1957boron,kumashiro1984crystal}. Recent theoretical studies
have broadened the range of structures of the B--P system to include compositions other than 1:1 and low-dimensional frameworks
\cite{cheng2022prediction,yu2026superconductivity}. In particular,
pentagonal B--P networks have been investigated in Cairo-type penta-BP$_2$
monolayers \cite{wen2022theoretical,tao2025first}, providing a structural
basis for related three-dimensional frameworks.

Here, the bulk B$_2$P is constructed from a two-dimensional motif rather than 
compressing a three-dimensional precursor. A single-layer pentagonal B--P
sheet first establishes the local coordination environment. Stacking two
such sheets generates a bilayer in which the underlying motif persists,
introducing an interlayer registry as an additional structural degree of freedom.
Extending this stacking sequence generalizes the motif into a fully
three-dimensional framework of compositionally adapted B$_2$P stoichiometry.
This assembly yields two semiconducting polymorphs with nearly identical
local bonding and enthalpies that are degenerate within numerical precision,
yet distinct in global symmetry: one belongs to the chiral enantiomorphic
space group $P4_1 2_1 2$, whereas the other crystallizes in the centrosymmetric
space group $P2_1/c$. Both structures have lower enthalpy than the
$I4_1/amd$ phase at ambient pressure; compression stabilizes the denser
metallic $I4_1/amd$ phase only above approximately 20~GPa. Consequently,
among the polymorphs considered here, the metallic phase predicted to
be superconductive \cite{yu2026superconductivity} is thermodynamically favored only
in the high-pressure regime. At the same time, a large kinetic barrier keeps
the chiral framework metastable beyond its thermodynamic stability field.

In Figure~\ref{fig:structures} we 
compare the previously reported diamond-like structure  B$_2$P with the two bulk polymorphs derived from a compositionally adapted pentagonal B$_2$P motif.
Table~\ref{tab:structural_params} in the Supplemental Material collects the crystallographic parameters
and local coordination environments of the three polymorphs. The
$I4_1/amd$ phase forms the most compact framework, with a volume of
31.02~\AA$^3$ per formula unit, while the penta-derived $P4_1 2_1 2$ and
$P2_1/c$ phases have essentially identical equilibrium volumes of
34.24~\AA$^3$ per formula unit. More importantly, the two penta-derived
polymorphs maintain the same coordination pattern and corresponding B--B
and B--P distances to approximately $10^{-3}$~\AA. The principal
difference is therefore not local bonding but long-range crystallographic
order. The tetragonal phase $P4_1 2_1 2$ contains a screw axis $4_1$ and belongs to a chiral enantiomorphic space group, while the monoclinic
phase $P2_1/c$ contains inversion symmetry and is achiral. This pair thus
provides the central structural comparison of the present work: nearly
unchanged local geometry supports two distinct global symmetry classes.
For reference, the $I4_1/amd$ polymorph reproduces the compact diamond-like
B$_2$P framework reported previously \cite{yu2026superconductivity}. Its
nearest-neighbor network consists of B zigzag chains bridged by P atoms,
 each B atom coordinated by two B and two P atoms, and each P atom coordinated by
four B atoms.

Among the three phases considered, only the
body-centered tetragonal structure $I4_1/amd$ (No.~141) is indexed in a
conventional unit cell rather than a primitive lattice. 

\subsection{Pressure-Induced Phase Stability}

\begin{figure}[h!]
    \centering
    \includegraphics[width=0.483\textwidth]{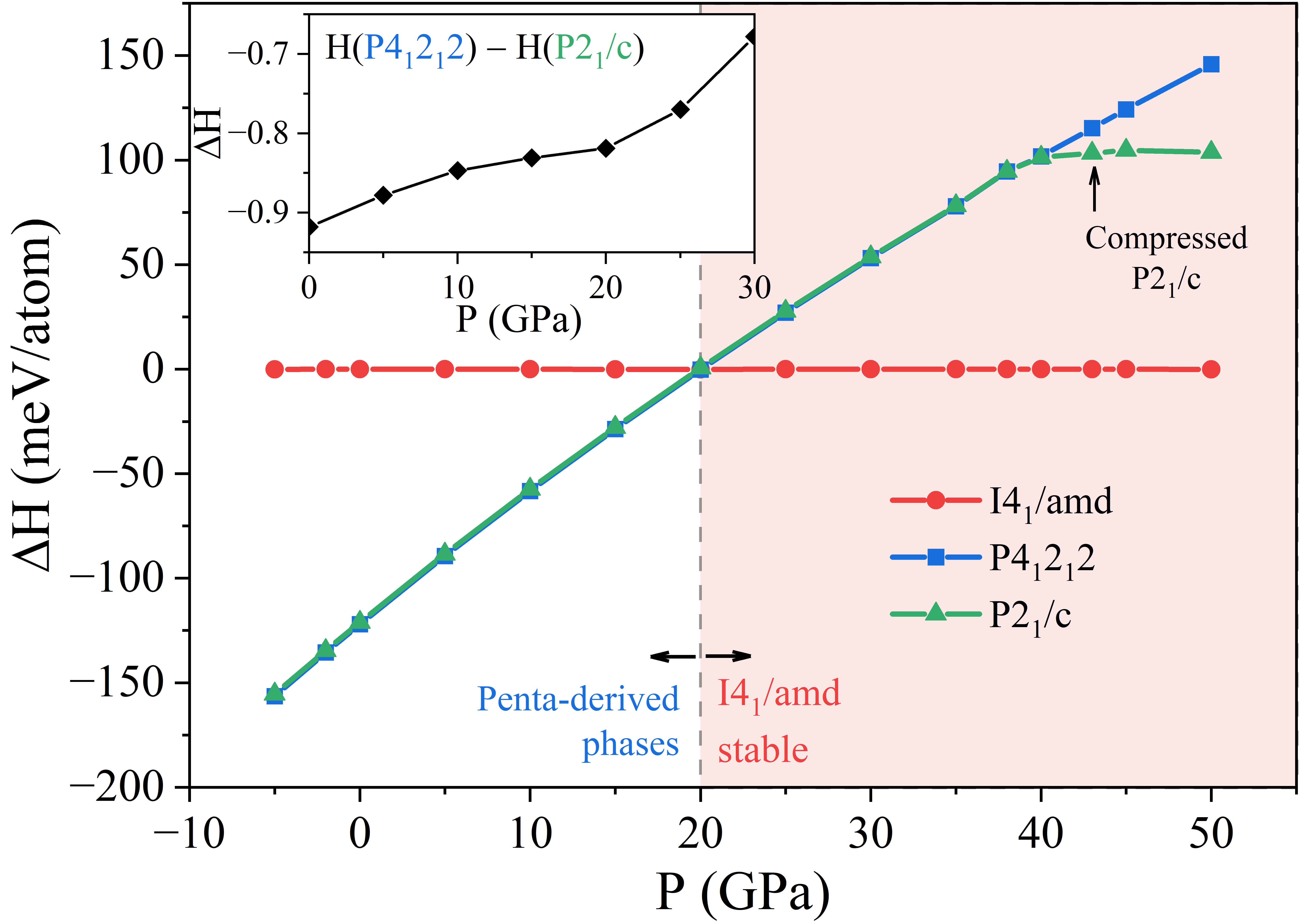}
    \caption{Pressure-dependent relative enthalpy per atom of bulk B$_2$P
    polymorphs, referenced to $I4_1/amd$. The nearly degenerate
    penta-derived phases are energetically favored at low pressure, whereas
    $I4_1/amd$ becomes the stable phase near 20~GPa. The inset shows
    $H(P4_1 2_1 2)-H(P2_1/c)$ in meV/atom.}
    \label{fig:entalpy}
\end{figure}

Figure~\ref{fig:entalpy} shows the relative enthalpies of the three B$_2$P
polymorphs as a function of pressure. At low pressure, the two penta-derived
phases are energetically favored over the previously reported diamond-like
$I4_1/amd$ structure \cite{yu2026superconductivity}. Their enthalpy curves
remain nearly indistinguishable, with $P4_1 2_1 2$ lower than $P2_1/c$ by
less than 1~meV/atom throughout the low-pressure region. Compression
progressively favors the denser $I4_1/amd$ phase, whose enthalpy crosses
those of $P2_1/c$ and $P4_1 2_1 2$ at 19.85 and 20.02~GPa, respectively.
The narrow separation between these crossings reflects the near degeneracy
of the penta-derived structures and defines a common transition region near
20~GPa.

The Supplemental Material gives further thermodynamic data. Pressure-dependent volumes show that the two penta-derived
phases follow nearly identical compression curves, while $I4_1/amd$
remains systematically more compact; the transition near 20~GPa is
accompanied by an approximately 8.7\% volume reduction
[Fig.~\ref{fig:pressure_stability}], which indicates a first-order transition.
An independent common-tangent construction of the $E(V)$ curves reproduces
the same transition region and volume discontinuity
[Fig.~\ref{fig:eos}]. The metastable branch $P2_1/c$ also displays
an isosymmetric volume discontinuity near 40~GPa, well above the pressure at
which $I4_1/amd$ is already thermodynamically favored.

\subsection{Transformation Pathway and Kinetic Barrier}

\begin{figure}[htbp]
    \centering
    \includegraphics[width=0.95\columnwidth]{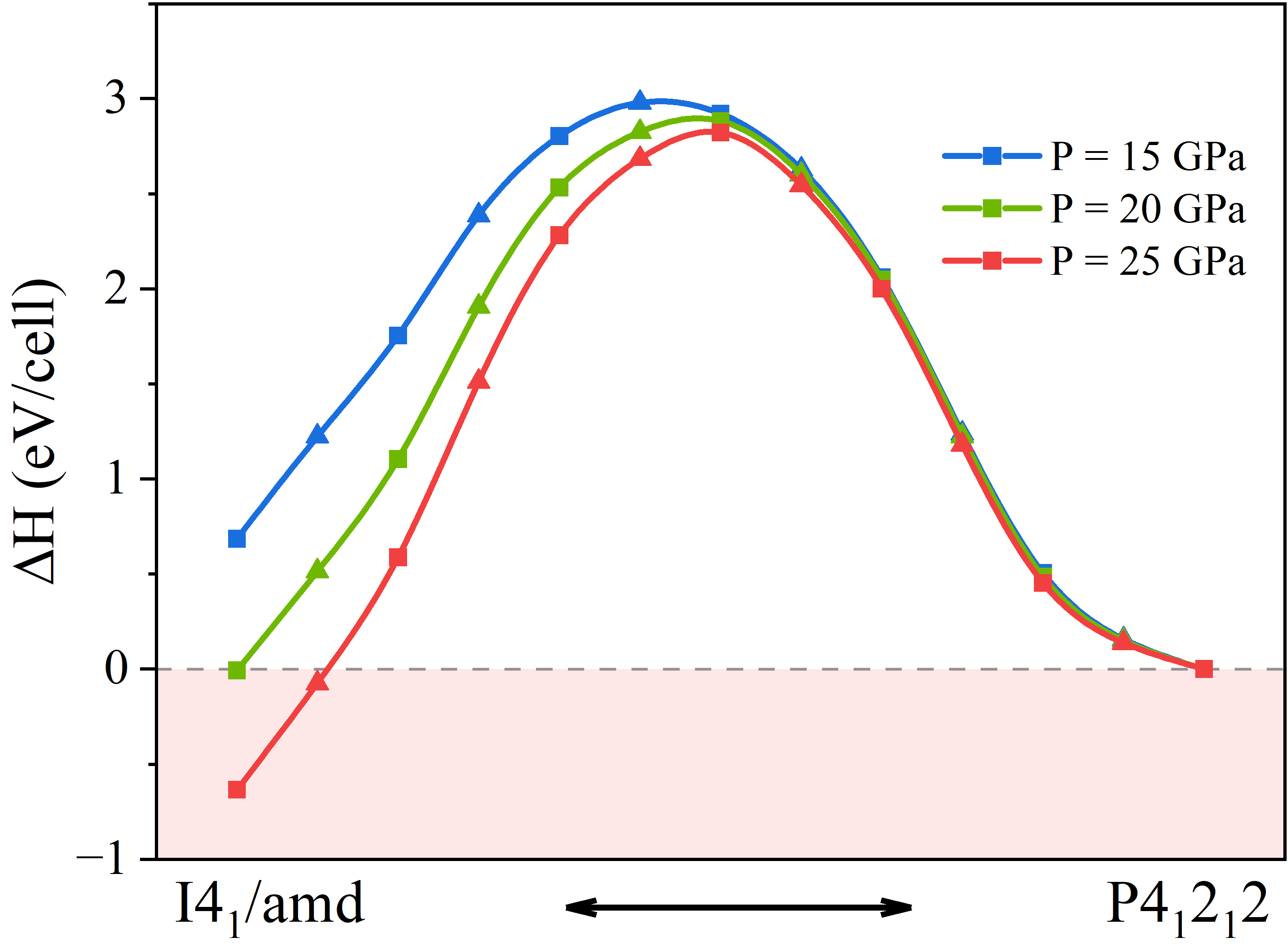}
    \caption{Enthalpy profiles for the solid-state transformation between the
    diamond-like $I4_1/amd$ phase and the chiral $P4_1 2_1 2$ phase, obtained from
    solid-state nudged elastic band calculations at 15, 20, and 25~GPa. Squares denote
    the seven explicitly calculated images of each path, while triangles and solid lines
    correspond to a shape-preserving piecewise cubic interpolation included only to guide
    the eye. Enthalpies are referenced to the $P4_1 2_1 2$ end point of each path and are
    given per 24-atom cell. The shaded region indicates enthalpies below this reference,
    which the $I4_1/amd$ end point enters above the transition pressure. The
    double-headed arrow indicates the transformation coordinate between the two end
    points.}
    \label{fig:neb}
\end{figure}

The equilibrium thermodynamics establishes where the transition becomes
favorable, but not whether the two frameworks can readily interconvert.
Figure~\ref{fig:neb} addresses this question using SS-NEB calculations \cite{sheppard2012generalized} connecting $P4_1 2_1 2$ and $I4_1/amd$ in a common
24-atom representation at 15, 20, and 25~GPa. The end-point enthalpies
recover the equilibrium crossover: $I4_1/amd$ lies above the chiral phase at
15~GPa, is nearly degenerate with it at 20~GPa, and becomes lower in
enthalpy at 25~GPa. Thus, pressure reverses the thermodynamic ordering while
the topology of the transformation profile remains essentially unchanged.
All three paths exhibit a single pronounced maximum with an activation
enthalpy, measured from the chiral phase, of approximately 120~meV/atom and
only a weak pressure dependence. Compression stabilizes the compact $I4_1/amd$ framework mainly through the $P\Delta V$ term rather than through a change in the internal-energy difference (Sec.~\ref{sec:SI_neb} of the Supplementary Material).

The pressure therefore tilts the end-point enthalpy difference much more strongly than it reshapes the barrier, and the transformation remains strongly activated at all three pressures, providing a kinetic basis for the persistence of the penta-derived framework beyond its equilibrium stability field.

\subsection{Electronic Structure}

\begin{figure}[htbp]
    \begin{minipage}{0.45\textwidth}
        \centering
        \includegraphics[width=\linewidth]{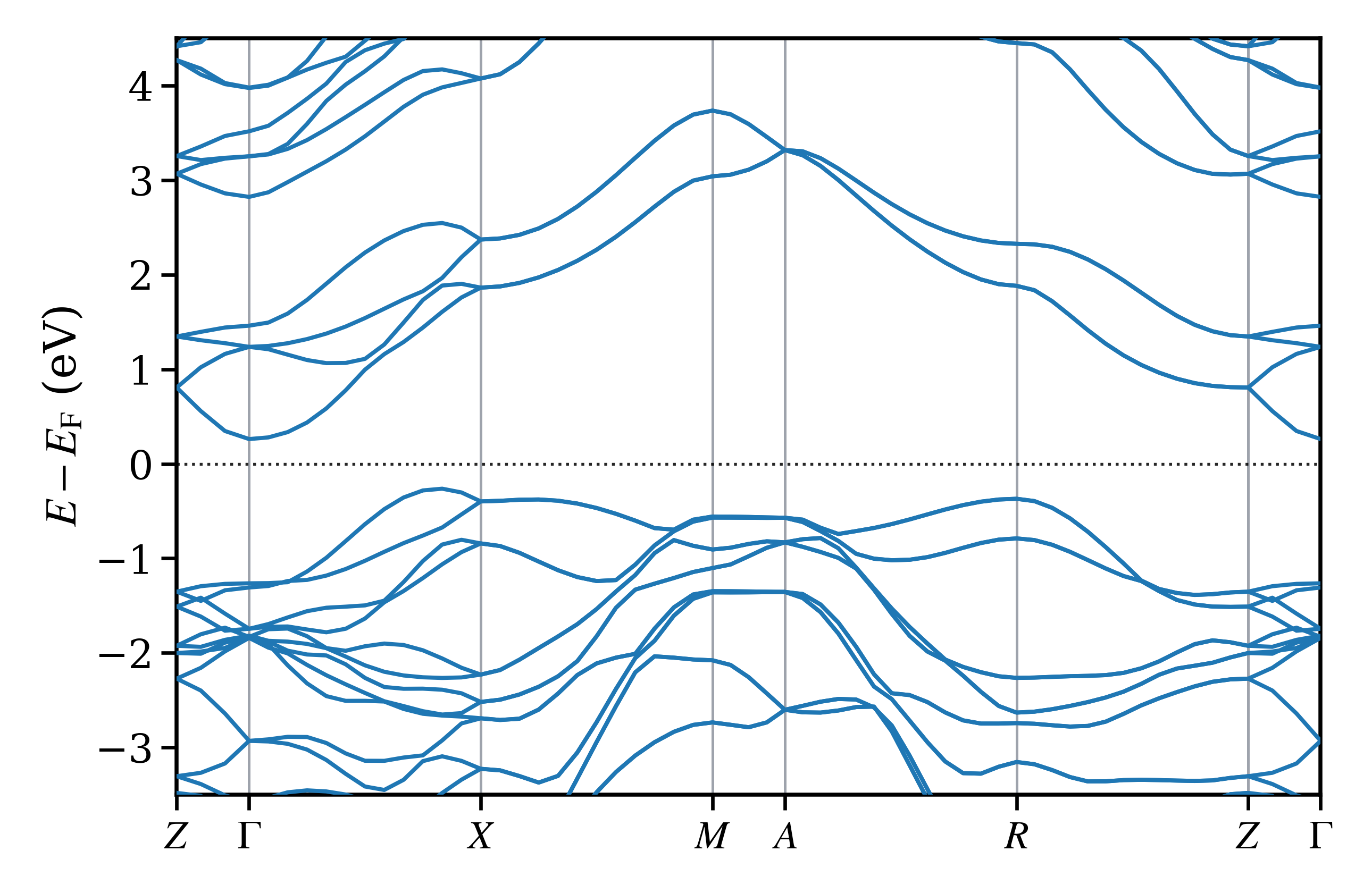}
    \end{minipage}%
    \caption{Electronic band structure calculated at the HSE06 level of bulk   $P4_1 2_1 2$ B$_2$P chiral phase at zero pressure.
    All energies are referenced to the Fermi level, $E_{\mathrm{F}}=0$~eV, indicated by the horizontal dashed line.}
    \label{fig:bandasHSE06}
\end{figure}

The three B$_2$P polymorphs exhibit qualitatively different electronic
structures. The PBE band structures and densities of states of the three polymorphs at zero pressure are given in Fig.~\ref{fig:bands_dos} of the Supplementary Material; the main text shows only the HSE06 bands of the chiral phase (Fig.~\ref{fig:bandasHSE06}). The $I4_1/amd$ phase is metallic,
with several dispersive bands crossing the Fermi level and a finite density
of states (DOS) at $E_{\mathrm F}$ [Fig.~\ref{fig:bands_dos}(a)]. This
reproduces the metallic character previously reported for diamond-like
B$_2$P and is associated with its predicted phonon-mediated superconductivity
through $\sigma$-bond metallization \cite{yu2026superconductivity}.
In contrast, both penta-derived polymorphs are semiconducting within the PBE approximation. The chiral phase $P4_12_12$ [Fig.~\ref{fig:bands_dos}(b)] exhibits an indirect fundamental band gap of $0.129\text{ eV}$ and a minimum direct gap of $0.954\text{ eV}$ (located at $\Gamma$). 
The centrosymmetric phase $P2_1/c$ displays a closely related electronic spectrum [Fig.~\ref{fig:bands_dos}(c)], with an indirect fundamental gap of $0.25\text{ eV}$ and a minimum direct separation of approximately $0.9\text{ eV}$ at $\Gamma$.

Despite their different long-range symmetries,
the two penta-derived polymorphs display comparable band-gap scales and
similar overall DOS profiles. Their conventional one-electron electronic
structures therefore remain closely related, consistent with their nearly
identical local coordination environments. However, inversion symmetry 
produces a qualitative distinction in their nonlinear optical response, as
discussed below.

Figure~\ref{fig:bandasHSE06} shows the calculated band structure at the HSE06 level of the $P4_12_12$ polymorph.
HSE06 opens the fundamental indirect gap to 0.523~eV and the minimum direct gap at $\Gamma$ to 1.435~eV, with the band edges at the same $\mathbf{k}$ points as in PBE (Table~\ref{tab:S3}). Because HSE06 also increases the valence-band dispersion, the correction of the direct gap (0.48~eV) exceeds that of the indirect gap (0.39~eV); the former sets the scissor used for the optical spectra.

\subsection{Nonlinear responses}

\subsubsection{Symmetry-Allowed Shift-Current Response}

\begin{figure}[htbp]
    \centering
    \includegraphics[width=0.95\columnwidth]{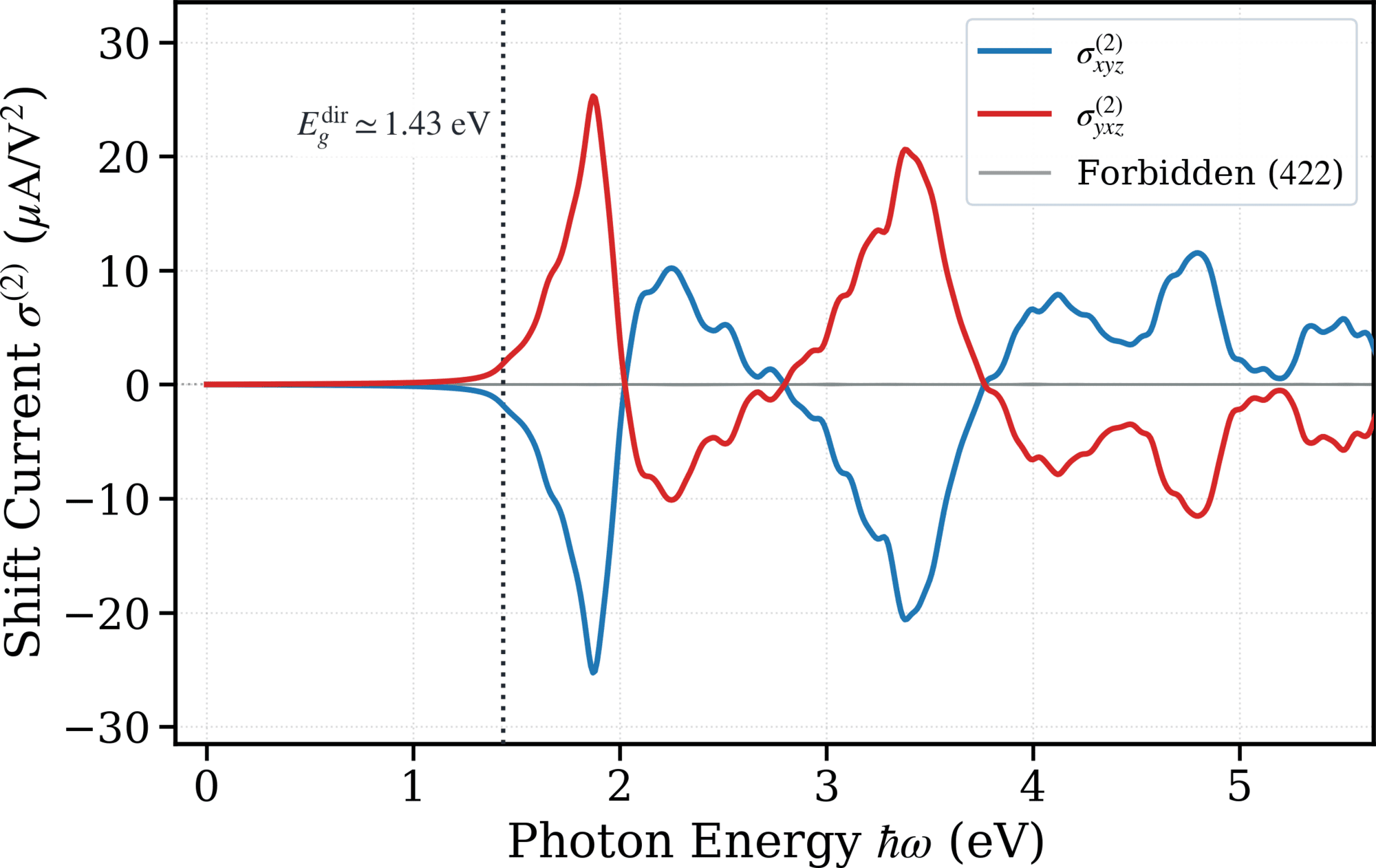}
    \caption{Shift-current conductivity of the chiral $P4_1 2_1 2$
    polymorph computed from PBE eigenstates with a scissor correction $\Delta=0.48$~eV fixed by the HSE06 direct gap. The symmetry-related components
$\sigma^{(2)}_{xyz}$ and $\sigma^{(2)}_{yxz}$ satisfy
$\sigma^{(2)}_{xyz}=-\sigma^{(2)}_{yxz}$ without any a posteriori
symmetrization; the components forbidden by the 422 point group (gray)
remain below 0.3\% of the maximum allowed response. The vertical dotted
line marks the HSE06 minimum direct gap, $E_g^{\mathrm{dir}}\simeq1.43$~eV. The weak spectral weight below $E_g^{\mathrm{dir}}$ arises from the
regularization of the $\delta$ function (1~meV tolerance) and
broadening. 
}
    \label{fig:shiftcurrent}
\end{figure}

Macroscopic second-order nonlinear optical (NLO) processes 
in crystals require broken spatial inversion symmetry ($\mathcal{P}: \mathbf{r} \to -\mathbf{r}$). Consequently, 
all odd-rank polar response tensors, including the electric-dipole shift-current conductivity, vanish identically in both the metallic $I4_1/amd$ and semiconducting $P2_1/c$ 
centrosymmetric phases. Only the noncentrosymmetric chiral polymorph $P4_12_12$ supports a finite bulk photovoltaic response. The shift current therefore distinguishes $P4_12_12$ from $P2_1/c$, two polymorphs with nearly identical structural and electronic properties, through a measurable photocurrent.

To quantify this response in the $P4_12_12$ phase, we evaluate the
shift-current conductivity tensor $\sigma^{(2)}_{\gamma\alpha\beta}(0;\omega,-\omega)$, symmetric under exchange of the optical polarization indices $\alpha$ and $\beta$, within the independent-particle length-gauge formalism \cite{sipe2000second,young2012first}:

\begin{multline}
\sigma^{(2)}_{\gamma\alpha\beta}
=\frac{\pi e^{3}}{\hbar V}\sum_{\mathbf{k}}\sum_{n\neq m}f_{nm}\\
\times\operatorname{Im}\!\left\{
 r_{mn}^{\alpha} r_{nm;\gamma}^{\beta}
 + r_{mn}^{\beta} r_{nm;\gamma}^{\alpha}
\right\}
\delta\!\left(\hbar\omega-\varepsilon_{mn}\right),
\label{eq:shift}
\end{multline}
where $V=N_k\Omega$ is the crystal volume ($N_k$ $\mathbf{k}$ points and unit-cell volume $\Omega$), $f_{nm} = f_n - f_m$ is the Fermi–Dirac occupation difference, $\varepsilon_{mn} = \varepsilon_m - \varepsilon_n$ denotes 
the interband transition energy, and $r^{\alpha}_{nm}$ and $r^{\beta}_{nm;\gamma}$ are the interband position matrix elements and their generalized derivatives, given in Sec.~\ref{sec:SI_nlo} of the Supplementary Material.

The point-group symmetry ($422$) reduces the shift-current tensor to a single independent component,
\begin{equation}
\sigma^{(2)}_{xyz} = -\sigma^{(2)}_{yxz},
 \label{eq:422}
\end{equation}
with $\sigma^{(2)}_{xzy} = \sigma^{(2)}_{xyz}$ and $\sigma^{(2)}_{yzx} = \sigma^{(2)}_{yxz}$ fixed by intrinsic permutation symmetry, while all remaining components vanish identically. This tensor has fewer independent components than those of the polar crystals usually studied in the bulk photovoltaic literature. Because the $422$ point group lacks a polar axis, the photocurrent originates entirely from crystallographic handedness rather than a macroscopic spontaneous polarization. Two direct experimental consequences follow 
from Eq.~(\ref{eq:422}). First, every component with $\gamma = z$ is forbidden, which means 
that no shift current can be generated along the tetragonal $c$ axis under any optical polarization. Second, because the surviving components couple orthogonal electric-field amplitudes ($y,z$ or $x,z$), a finite response requires light with field components both parallel and perpendicular to the $c$ axis; consequently, the shift current vanishes at normal incidence on a $c$-cut crystal surface.

As shown in Fig.~\ref{fig:shiftcurrent}, the computed tensor satisfies these constraints without any a posteriori symmetrization, with residuals below 0.3\% of the peak response (Sec.~\ref{sec:SI_nlo}).

Spectrally, the shift current switches on at the corrected direct gap,
$E_g^{\mathrm{dir}}\simeq1.43$~eV, rather than at the much smaller indirect
gap (0.52~eV in HSE06), as expected for vertical interband transitions; the weak
tail below $E_g^{\mathrm{dir}}$ reflects the spectral broadening. Above this threshold, $\sigma^{(2)}_{xyz}$ reaches $-25.3~\mu$A/V$^2$ at 1.87~eV (663~nm) and alternates in sign at higher energies (Table~\ref{tab:nlo}). Compared to PBE, all features shift rigidly by $\Delta$ with unchanged amplitudes, as expected for a scissor correction \cite{nastos2005scissors}.
The near-edge magnitude is comparable to or larger than the values computed
at the same independent-particle level for prototypical polar
ferroelectrics such as BaTiO$_3$ \cite{young2012first}, although it remains below
those of the most efficient polar shift-current materials, such as single-layer
monochalcogenides such as GeS \cite{cook2017design,rangel2017large}, and is obtained here without any spontaneous polarization.
Excitonic effects beyond the independent-particle approximation can
redistribute spectral weight near the edge \cite{Yang-Hao2021}, but they cannot alter the
symmetry-enforced tensor form. Finally, the shift current provides a
direct electrical reading of structural chirality: because the opposite
enantiomorph $P4_32_12$ is related to $P4_12_12$ by spatial inversion and
$\sigma^{(2)}_{\gamma\alpha\beta}$ is a polar third-rank tensor, every
component reverses the sign between the enantiomorphs, producing opposite
photocurrents under identical illumination.

Because the shift current is generated only where light is absorbed, its efficiency per absorbed power is better measured by the Glass coefficient $G$, the ratio of the shift-current density to the absorbed power density [Eq.~(\ref{eq:glass})]. Above the direct gap, $|G_{45^\circ}|$ reaches $4.6\times10^{-9}$~cm/V near 1.86~eV (Table~\ref{tab:nlo} and Fig.~\ref{fig:glass_cpge}). For orientation, measured Glass coefficients are $0.8$--$1.3\times10^{-9}$~cm/V in Fe-doped LiNbO$_3$ at 1.96--2.33~eV \cite{yue2000role} and $0.39$--$0.65\times10^{-9}$~cm/V in BiFeO$_3$ films at 3.06~eV \cite{bhatnagar2013role}, although these refer to other components and geometries.

\subsubsection{Circular Photogalvanic Response}

The chiral point group also allows the CPGE, an injection current whose growth rate is set by the tensor $\beta_{ab}$ [Eq.~(\ref{eq:cpge})]. Within the same independent-particle length-gauge formalism \cite{sipe2000second,dejuan2017quantized},
\begin{multline}
\beta_{ab}(\omega)=\frac{\pi e^{3}}{\hbar V}\sum_{\mathbf{k}}\sum_{n,m}f_{nm}\,\Delta^{a}_{mn}\\
\times\epsilon_{bcd}\operatorname{Im}\!\left\{r^{c}_{nm}r^{d}_{mn}\right\}\delta\!\left(\hbar\omega-\varepsilon_{mn}\right),
\label{eq:beta}
\end{multline}
where $\Delta^{a}_{mn}$ is the difference of band velocities (Sec.~\ref{sec:SI_nlo}), $\epsilon_{bcd}$ is the Levi-Civita symbol, and the other quantities are those of Eq.~(\ref{eq:shift}). The shift current depends on the phase of the interband matrix elements through $r^{\beta}_{nm;\gamma}$, whereas $\beta_{ab}$ depends on the velocity difference between the bands and on the antisymmetric product $\operatorname{Im}\{r^{c}_{nm}r^{d}_{mn}\}$, a local Berry curvature of the transition. In 422, $\beta_{ab}$ is diagonal, with $\beta_{xx}=\beta_{yy}\neq\beta_{zz}$, so circularly polarized light at normal incidence on a $c$-cut surface drives a current along $c$, exactly where the shift current vanishes.

\begin{figure}[ht]
    \centering
    \includegraphics[width=0.95\columnwidth]{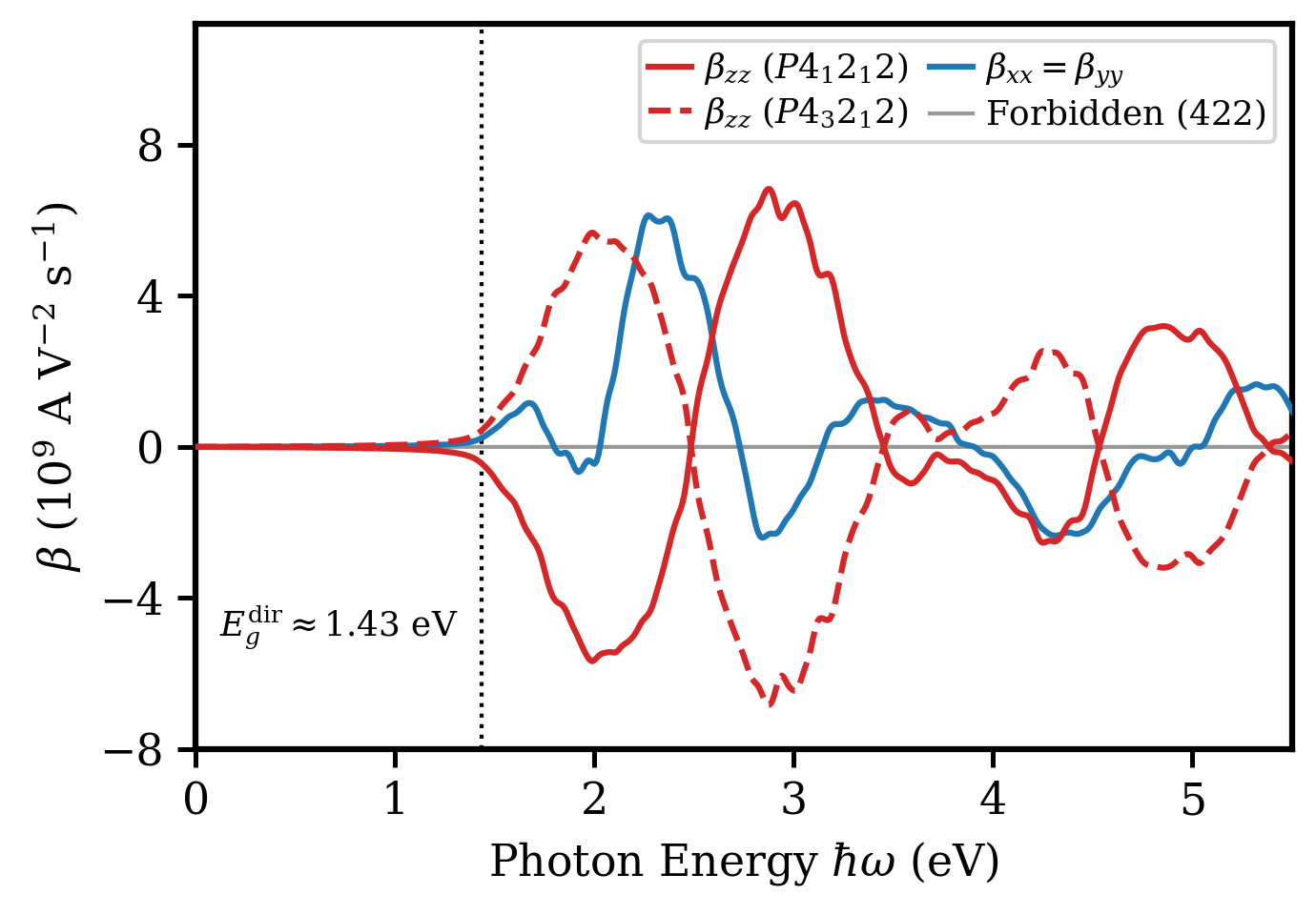}
\caption{
Circular injection tensor $\beta_{zz}$ of $P4_12_12$ (solid) and of $P4_32_12$ from an independent calculation (dashed), $\beta_{xx}=\beta_{yy}$, and the largest component forbidden by 422 (gray). The two enantiomorphs give $\beta_{zz}$ of opposite sign to within 0.04\%, and the forbidden components stay below 0.017\% of the maximum of $|\beta_{zz}|$. The dotted line marks $E_g^{\mathrm{dir}}=1.43$~eV.(PBE eigenstates with $\Delta_{\mathrm{dir}}=0.480$~eV, $\eta=0.05$~eV). }
\label{fig:cpge}
\end{figure}

As shown in Fig.~\ref{fig:cpge} the calculated $\beta_{zz}$ is negative near the edge, changes sign at 2.48~eV, and reaches $+6.8\times10^{9}$~A\,V$^{-2}$\,s$^{-1}$ at 2.87~eV (Table~\ref{tab:nlo}); the components forbidden by 422 stay below 0.017\% of this maximum. 
The current reverses with the light helicity, and an independent calculation for $P4_32_12$ gives $\beta_{zz}$ of opposite sign. The steady-state current scales with the momentum relaxation time $\tau$; for $\tau=10$~fs, $\tau\beta_{zz}$ is $-57~\mu$A/V$^2$ at 1.99~eV.

\subsubsection{Second-Harmonic Generation}

Second-harmonic generation (SHG) converts two photons at frequency $\omega$
into one photon at $2\omega$. Within the electric-dipole approximation, the
response is described by the third-rank susceptibility
$\chi^{(2)}_{\gamma\alpha\beta}(-2\omega;\omega,\omega)$, symmetric in its
last two indices. As in the case of the shift current, this tensor vanishes identically in the
centrosymmetric $I4_1/amd$ and $P2_1/c$ phases. For the 422 ($D_4$) point
group of $P4_12_12$, all components with repeated Cartesian indices vanish.
The fourfold axis imposes $\chi^{(2)}_{yxz}=-\chi^{(2)}_{xyz}$ and
$\chi^{(2)}_{zyx}=-\chi^{(2)}_{zxy}$; combined with intrinsic permutation
symmetry, the latter forces $\chi^{(2)}_{zxy}=\chi^{(2)}_{zyx}=0$. The tensor
therefore reduces to a single independent component,
\begin{equation}
\chi^{(2)}_{xyz}=\chi^{(2)}_{xzy}=-\chi^{(2)}_{yxz}=-\chi^{(2)}_{yzx},
\label{eq:chi422}
\end{equation}
i.e.\ $d_{14}=-d_{25}$ in contracted notation. This component is forbidden
under Kleinman symmetry \cite{kleinman1962nonlinear}, which would require $d_{14}=d_{25}$. Consequently,
$\chi^{(2)}_{xyz}$ must vanish in the static limit, and any finite SHG in
$P4_12_12$ is purely dispersive. It is controlled by interband resonances
rather than by a static polarizability of the lattice, which is the optical
counterpart of the absence of a polar axis.

We compute $\chi^{(2)}$ with the length-gauge expressions of Refs.~\cite{sipe1993nonlinear,aversa1995nonlinear,hughes1996calculation}, which separate a purely interband and a mixed interband--intraband contribution; the full expressions are given in Sec.~\ref{sec:SI_nlo} of the Supplemental Material.

Figure~\ref{fig:modshg} shows the modulus of $\chi^{(2)}_{xyz}$; its real and imaginary parts are given in Fig.~\ref{fig:shg} of the Supplementary Material. The static value,
$|\chi^{(2)}_{xyz}(0)|=3.75$~pm/V, is below 1\% of the peak; since it must vanish by symmetry, we treat it as a numerical residual from finite broadening and sampling. The response switches on at the two-photon threshold, $\hbar\omega\simeq E_g^{\mathrm{dir}}/2\approx0.72$~eV,
and reaches a first maximum of 510~pm/V at 1.33~eV (932~nm), with the second harmonic at 2.66~eV; the global maximum, 527~pm/V, occurs at 2.25~eV (Table~\ref{tab:nlo}).

The first maximum lies about 0.1~eV below the direct gap, so it is dominated by the resonance $2\omega$: the fundamental is not absorbed by vertical transitions (apart from the broadening tail), and only weak phonon-assisted absorption across the indirect 0.52~eV gap
remains. The global maximum, by contrast, lies above $E_g^{\mathrm{dir}}$
and is doubly resonant. The smaller indirect-gap correction changes the first maximum by less than 10\% (Table~\ref{tab:S3}).
Excitonic effects can further redistribute the spectral weight, but none of these corrections alters the tensor structure of Eq.~(\ref{eq:chi422}).

With these caveats, Table~\ref{tab:shg_benchmark}  
places the computed resonant peak alongside the reported susceptibilities of representative noncentrosymmetric
materials. The comparison is indicative only, since most entries are
measured, often off resonance, and refer to different tensor components.
 However, it shows that the nonpolar chiral framework $P4_12_12$ supports 
resonant SHG magnitudes comparable to those of strongly nonlinear
semiconductors such as GaAs, without spontaneous polarization. Trigonal Te, which is also chiral and nonpolar, is the closest experimental analog: its measured $|\chi^{(2)}_{xxx}|$ is $1140\pm380$~pm/V at a fundamental wavelength of 28.0~$\mu$m \cite{sherman1973absolute}, and first-principles calculations for bulk Te also give a large $\chi^{(2)}_{xyz}$ \cite{cheng2019large}. Finally,
because $\chi^{(2)}$ is a third-rank polar tensor, $\chi^{(2)}_{xyz}$ changes
sign between the $P4_12_12$ and $P4_32_12$ enantiomorphs. Phase-sensitive
SHG measurements can therefore map handedness domains directly, which offers
a practical test for the racemic or stacking-disordered domains that the
near degeneracy with $P2_1/c$ makes probable.

 \begin{figure}[ht]
    \centering
    \includegraphics[width=0.95\columnwidth]{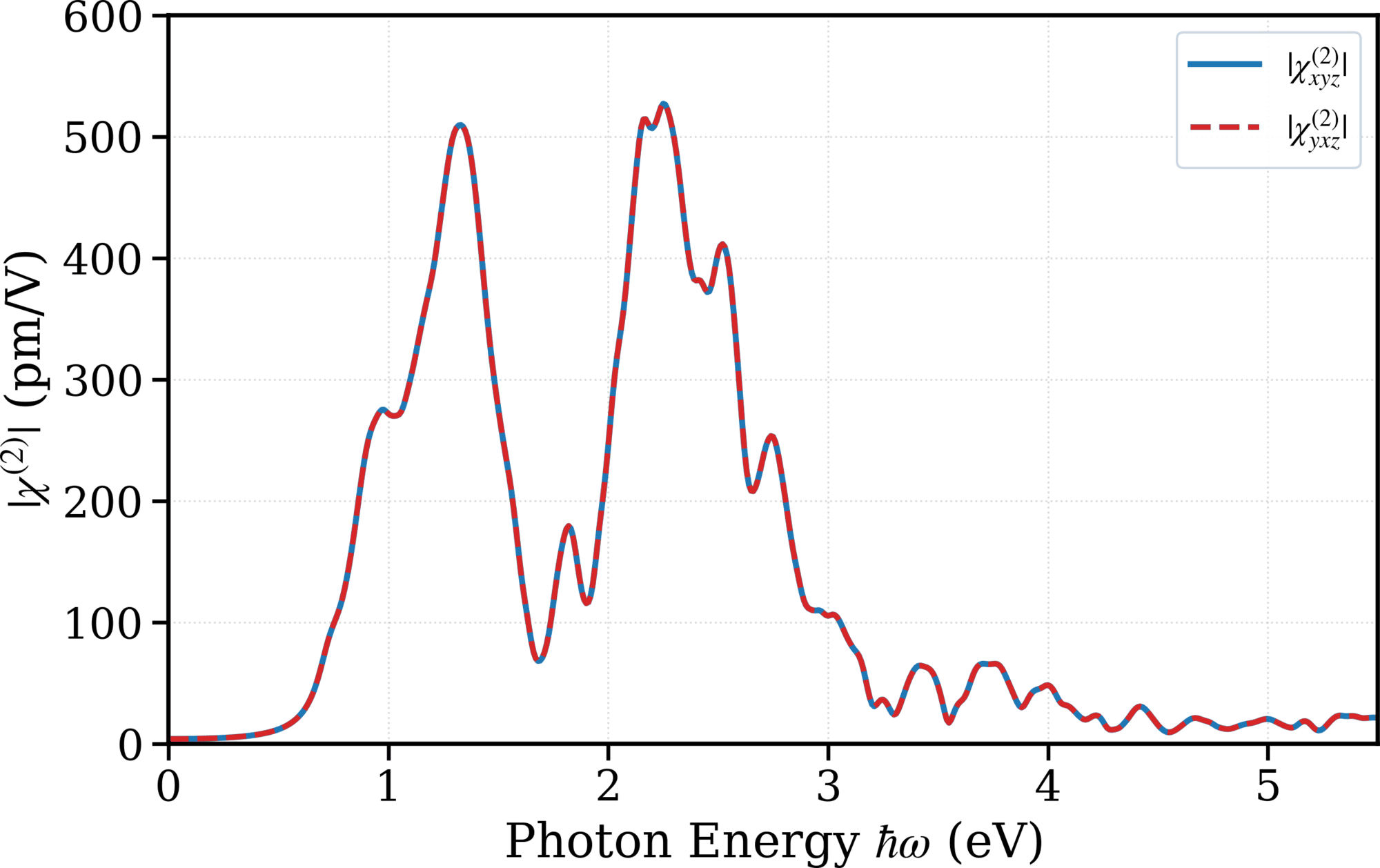}
    \caption{Modulus of the SHG susceptibility of the chiral $P4_12_12$ polymorph
(PBE with scissor $\Delta=0.48$~eV, $\eta=0.05$~eV). Solid and dashed lines show $|\chi^{(2)}_{xyz}|$ and $|\chi^{(2)}_{yxz}|$, which coincide as required by the 422 symmetry.}
    \label{fig:modshg}
\end{figure}

\begin{table*}[htbp]
    \centering
    \caption{Second-harmonic susceptibilities of representative
noncentrosymmetric materials. The value for B$_2$P is a computed resonant
peak (PBE with scissor $\Delta=0.48$~eV, independent-particle approximation); the other entries are
experimental values from the cited references, given as $|\chi^{(2)}|=2|d|$, often off resonance and for
different tensor components, so the comparison is indicative only.}
    \label{tab:shg_benchmark}
    \begin{tabular}{l|c|c|c|c}
        \toprule
        Material & Space Group / Class & Component & $|\chi^{(2)}|$ (pm/V) & Photon energy \\
        \midrule
Penta-B$_2$P (this work) & $P4_12_12$ (chiral, nonpolar) &
$|\chi^{(2)}_{xyz}|$ & 510 & 1.33~eV/932~nm ($2\omega$-resonant) \\
        GaAs\cite{bergfeld2003second} & $F\bar{4}3m$ (Zincblende) &
        $|\chi^{(2)}_{xyz}|$ & 750$\pm$40 & 1.46~eV ($2\hbar\omega=2.91$~eV, $E_1$) \\
        GaAs\cite{Shoji1997} & $F\bar{4}3m$ (Zincblende) & $|\chi^{(2)}_{xyz}|$ & 340 & 1.17~eV (1064~nm) \\
        Te\cite{sherman1973absolute} & $P3_121$ (chiral, nonpolar) & $|\chi^{(2)}_{xxx}|$ & 1140$\pm$380 & 0.044~eV (28.0~$\mu$m) \\
        LiNbO$_3$\cite{Shoji1997} & $R3c$ (Ferroelectric) & $|\chi^{(2)}_{zzz}|$ & 39--51 & 0.94--1.46~eV (852--1313~nm) \\
        BaTiO$_3$\cite{Miller1964} & $P4mm$ (Perovskite) & $|\chi^{(2)}_{zzz}|$ & 11--14 & 1.17~eV (1060~nm) \\
        GaN\cite{MIRAGLIOTTA1999319} & $P6_3mc$ (Wurtzite) & $|\chi^{(2)}_{zzz}|$ & 8--10 & 1.17~eV (1064~nm) \\
        MoS$_2$ nanosheets \cite{Bredillet2020}& $P\bar{6}m2$ (monolayer) & $|\chi^{(2)}_{xxx}|$ & 130--250 & 1.17--1.43~eV (1064--870~nm) \\
        TaAs\cite{wu2017giant} & $I4_1md$ (Weyl Semimetal) & $|\chi^{(2)}_{zzz}|$ & 7200$\pm$1100 & 1.55~eV (800~nm) \\
        \bottomrule
    \end{tabular}
\end{table*}

\section{Summary and outlook}

The penta-derived B$_2$P polymorphs $P4_12_12$ and $P2_1/c$ isolate the role of global symmetry: they share the same local motif, bond lengths within $10^{-3}$~\AA, equilibrium volume, and enthalpy within 1~meV/atom, and differ in their long-range order:  chiral stacking has a point group 422, whereas the centrosymmetric one has a point group $2/m$. Of these differences, inversion determines the second-order optical response, switching it off in $P2_1/c$ and on in $P4_12_12$. In $P2_1/c$, the shift current and SHG vanish identically; in chiral $P4_12_12$, the nonpolar 422 point group leaves one independent component of each tensor. The shift current reaches $-25.3~\mu$A/V$^2$ at 1.87~eV, comparable to BaTiO$_3$ at the same level of theory, with a Glass coefficient of up to $4.6\times10^{-9}$~cm/V just above the direct gap. The computed SHG susceptibility (scissor-corrected independent-particle approximation) reaches 510~pm/V at 1.33~eV and 357~pm/V at 1064~nm, close to the measured 340~pm/V of GaAs at that wavelength. The crystal reaches these magnitudes without spontaneous polarization.

The 422 symmetry turns these responses into selection rules that the experiment can test directly. Under linearly polarized light, the shift current flows only perpendicular to $c$ and requires field components both along and perpendicular to $c$. Under circularly polarized light at normal incidence on a $c$-cut surface, the shift current vanishes and only the injection current along $c$ remains, reversing with helicity. Every response changes sign between the $P4_12_12$ and $P4_32_12$ enantiomorphs. Because the chiral and centrosymmetric stackings are nearly degenerate, real samples will likely contain stacking faults and handedness domains, and phase-sensitive SHG or helicity-resolved photocurrent maps can image them.

The chiral framework is also robust. It is dynamically stable, maintains its structure in molecular dynamics at 1200~K over 14~ps, and transforms into the denser metallic $I4_1/amd$ phase near 20~GPa only across an enthalpy barrier of about 120~meV/atom, an upper bound for a concerted path. Excitonic effects beyond the independent-particle approximation may shift and redistribute spectral weight, but they cannot change the tensor forms, the selection rules, or the sign reversal between enantiomorphs. More generally, polymorph pairs that share a local motif but differ in the presence of inversion offer a way to search for bulk photovoltaic and nonlinear optical materials in which handedness, not polarity, sets the response.

\section*{Acknowledgments}
JWG and MP acknowledge financial support from ANID-FONDECYT (Chile) grant N. 1262499. Powered@NLHPC: This 
research was partially supported by the NLHPC 
supercomputing infrastructure (CCSS210001). JDCA would like to thank Universidad de Medellín for the computational support.

\bibliography{suya}


\clearpage
\onecolumngrid

\setcounter{page}{1}
\renewcommand{\thepage}{S\arabic{page}}

\setcounter{figure}{0}
\renewcommand{\thefigure}{S\arabic{figure}}

\setcounter{table}{0}
\renewcommand{\thetable}{S\arabic{table}}

\setcounter{equation}{0}
\renewcommand{\theequation}{S\arabic{equation}}

\setcounter{section}{0}
\renewcommand{\thesection}{S\Roman{section}}

\setcounter{subsection}{0}

\clearpage
\onecolumngrid

\begin{center}

{\large\bfseries
Supplemental Material for
``Chirality without polarity: second-order optical responses between penta-B$_2$P polymorphs''
\par}

\vspace{1em}

J. W. Gonz\'alez,$^{1,*}$ M. Pacheco,$^{2}$ and J. D. Correa$^{3}$

\vspace{0.5em}

{\small
$^{1}$Departamento de F\'isica, Universidad de Antofagasta,
Av. Angamos 601, Casilla 170, Antofagasta, Chile\\
$^{2}$Departamento de F\'isica, Universidad T\'ecnica Federico Santa Mar\'ia, Av. Espa\~na 1680, Casilla 110V, Valpara\'iso, Chile\\
$^{3}$Instituto de Ciencias  B\'asicas, Facultad  de Ingenier\'{\i}as,  Universidad de Medell\'{\i}n, Medell\'{\i}n, Colombia\\
$^{*}$Corresponding author: jhon.gonzalez@uantof.cl
}

\end{center}

\vspace{1em}

\section{Structural parameters}

Table~\ref{tab:structural_params} collects the optimized crystallographic
parameters and nearest-neighbor coordination environments of the three bulk
B$_2$P polymorphs. The two penta-derived phases have essentially identical
volumes and local B-B and B-P geometries despite their different
space-group symmetries, supporting the separation between local bonding and
the long-range crystallographic order discussed in the main text.

\begin{table*}[htbp]
    \centering
    \caption{Structural parameters and local coordination environments of the three bulk B$_2$P polymorphs at zero pressure.}
    \label{tab:structural_params}
    \begin{tabular}{l|c|c|c}
        \toprule
        Property & $I4_1/amd$ & $P4_1 2_1 2$ & $P2_1/c$ \\
        \midrule
        Space group (No.) & 141 & 92 & 14 \\
        Crystal system & Tetragonal & Tetragonal & Monoclinic \\
        $a$ (\AA) & 3.133 & 4.408 & 4.393 \\
        $b$ (\AA) & 3.133 & 4.408 & 4.421 \\
        $c$ (\AA) & 12.641 & 14.099 & 7.674 \\
        $\beta$ ($^\circ$) & 90.000 & 90.000 & 113.217 \\
        Volume per f.u. (\AA$^3$) & 31.02 & 34.24 & 34.24 \\
        Atoms per cell & 8 B, 4 P & 16 B, 8 P & 8 B, 4 P \\
        B-B distances (\AA) & 1.760 & 1.700, 1.786, 1.829 & 1.700, 1.786, 1.828 \\
        B-P distances (\AA) & 1.960 & 1.946--1.976 & 1.946--1.976 \\
        B coordination & 4-fold (2B, 2P) & 4-fold and 5-fold & 4-fold and 5-fold \\
        P coordination & 4-fold (4B) & 4-fold (4B) & 4-fold (4B) \\
        Chirality & Achiral & \textbf{Chiral} & Achiral \\
        \bottomrule
    \end{tabular}
\end{table*}

\section{Pressure-induced phase changes and transformation paths}
\label{sec:SI_neb}

\begin{figure*}[htbp]
    \centering
    \includegraphics[width=0.45\textwidth]{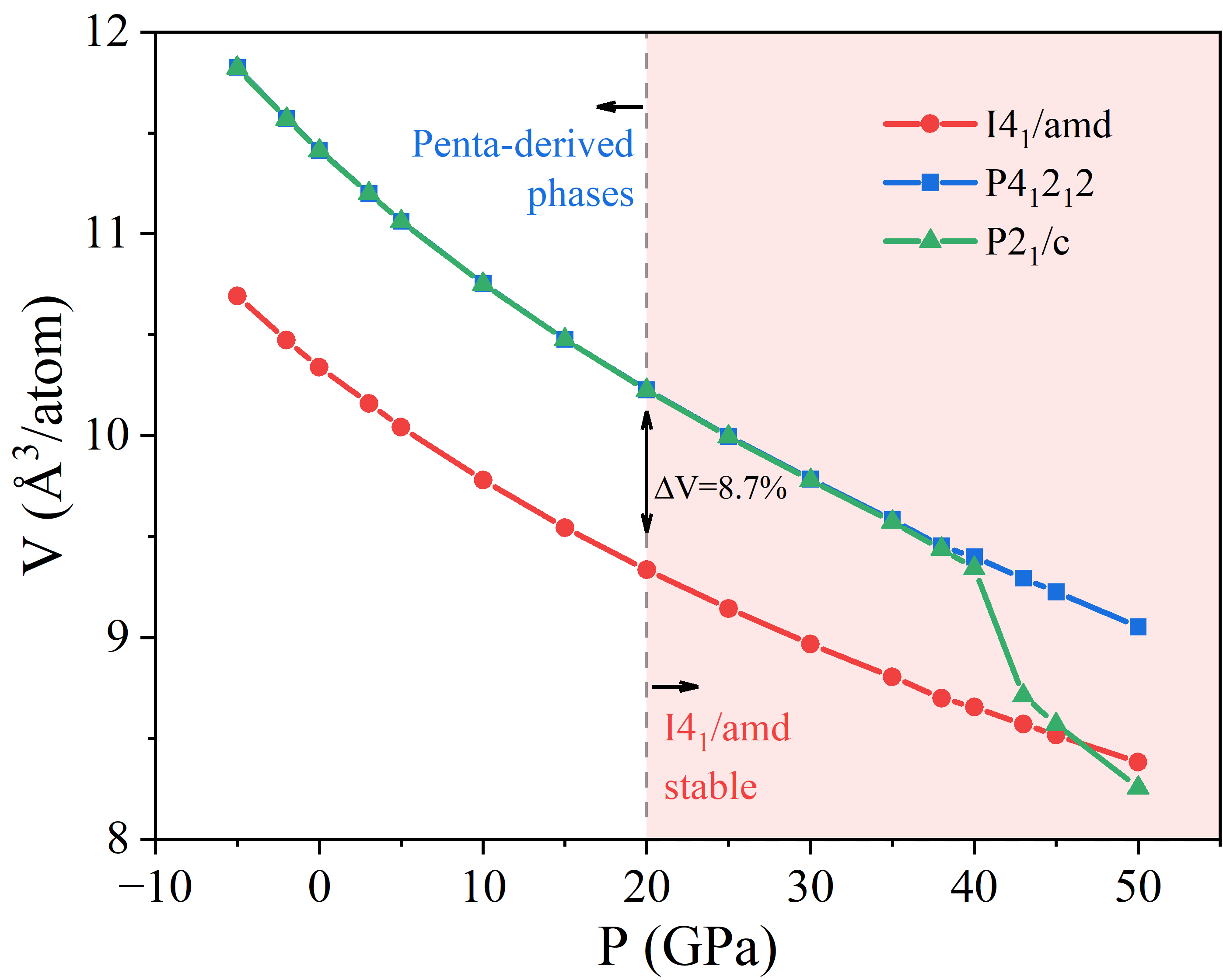}
\caption{Pressure-dependent thermodynamic properties of bulk B$_2$P polymorphs.
 Volume per atom versus pressure. The transition to $I4_1/amd$ reduces volume by 8.7\%. The discontinuity observed in the $P2_1/c$ branch near 40~GPa indicates an isosymmetric transformation. The dashed line indicates the main transition pressure, and the shaded region represents the stability field of $I4_1/amd$.}
    \label{fig:pressure_stability}
\end{figure*}

\begin{figure}[htbp]
\centering
\includegraphics[width=0.45\columnwidth]{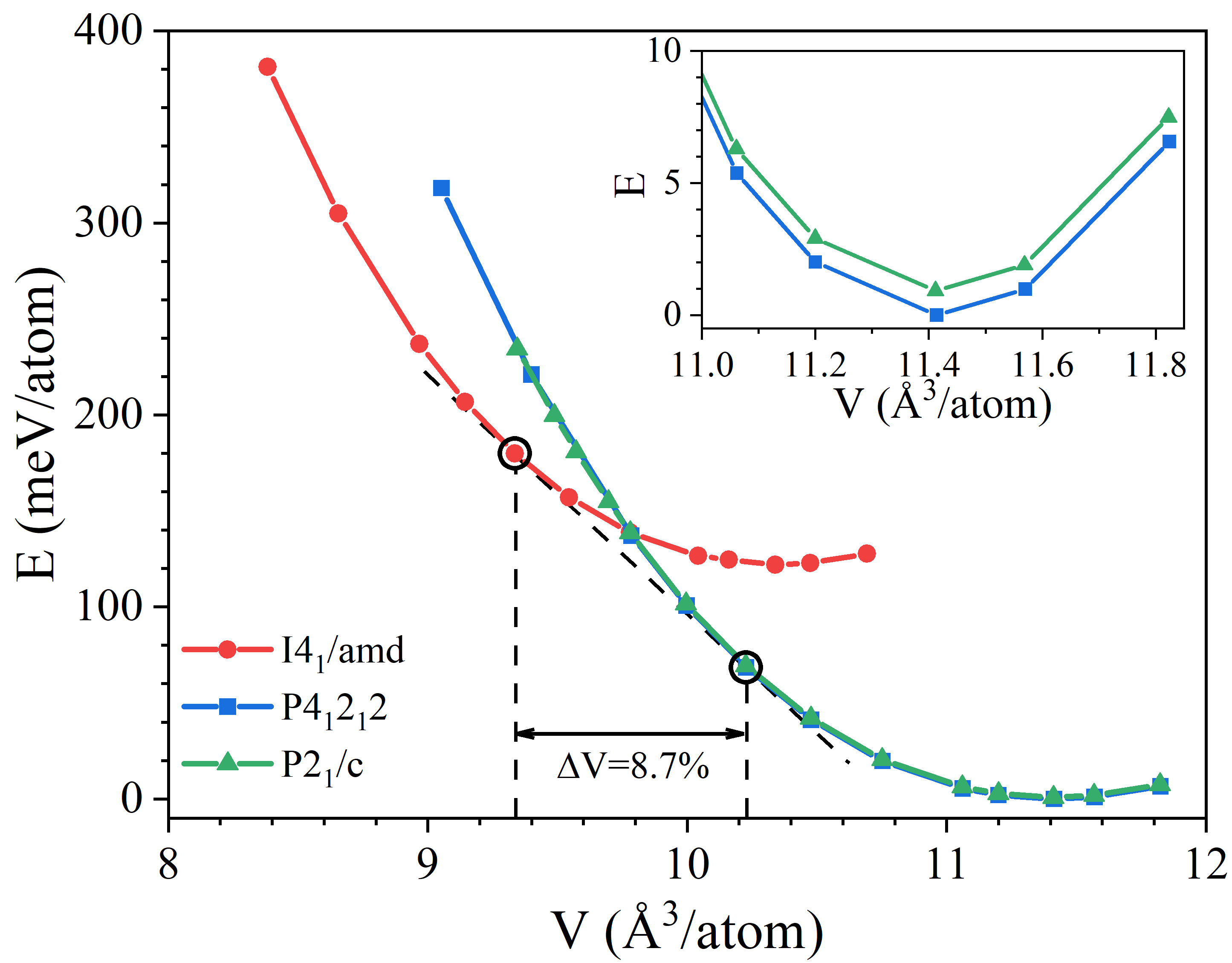}
    \caption{Energy--volume relations of the three bulk B$_2$P polymorphs.
Energies are referenced to a common energy zero, preserving the relative
energetics among the three phases. The $P4_1 2_1 2$ and $P2_1/c$ phases
exhibit nearly coincident minima at larger equilibrium volumes, whereas
the $I4_1/amd$ phase has its minimum at a smaller volume. The dashed lines
show the common-tangent construction between the penta-derived and
$I4_1/amd$ branches, yielding a transition pressure of approximately
20~GPa. The horizontal separation between the tangent points corresponds
to a volume discontinuity of approximately 8.7\%, consistent with the
pressure-dependent volume curves in Fig.~\ref{fig:pressure_stability}. The inset
enlarges the equilibrium region of the nearly degenerate
$P4_1 2_1 2$ and $P2_1/c$ phases.}
    \label{fig:eos}
\end{figure}

Figures~\ref{fig:pressure_stability} and \ref{fig:eos} provide a complementary
thermodynamic characterization of the pressure-induced transition. The
volume curves show the systematically denser character of $I4_1/amd$ and the
approximately 8.7\% volume discontinuity near 20~GPa. In contrast, the
energy--volume curves independently reproduce the same transition region by
a common-tangent construction. The near overlap of the $P4_1 2_1 2$ and
$P2_1/c$ branches reflects their close structural and energetic relationship.

The decomposition $H=E+PV$ separates the thermodynamic driving force from the kinetic barrier. Between 15 and 25~GPa, $E(I4_1/amd)-E(P4_1 2_1 2)$ remains positive and changes only from 2.805 to 2.597~eV per 24-atom cell, while the contribution $P\Delta V$ evolves from $-2.121$ to $-3.231$~eV per cell and reverses relative stability near 20~GPa. Compression therefore stabilizes the compact $I4_1/amd$ framework primarily through its lower volume rather than through a large change in the internal-energy landscape.

\section{Finite-temperature stability}

We test the thermal stability of the chiral $P4_12_12$ phase with ab initio molecular dynamics in \textsc{Quantum ESPRESSO}, using a $2\times2\times1$ supercell (96 atoms, $8.816\times8.816\times14.099$~\AA$^3$) at fixed cell, cutoffs of 60~Ry and 600~Ry, Marzari-Vanderbilt smearing of 0.02~Ry, $\Gamma$-point sampling of the Brillouin zone, and a time step of 0.968~fs. We control the temperature with a Berendsen thermostat at 300 and 1200~K, and each fixed-cell trajectory covers approximately 14~ps. At 300~K we also run a 15~ps variable-cell trajectory (vc-MD) at zero pressure with Parrinello-Rahman cell dynamics and velocity rescaling, in which all cell vectors evolve freely. The first 2~ps of every trajectory are discarded as equilibration.

\begin{figure}[htbp]
\centering
\includegraphics[width=0.55\textwidth]{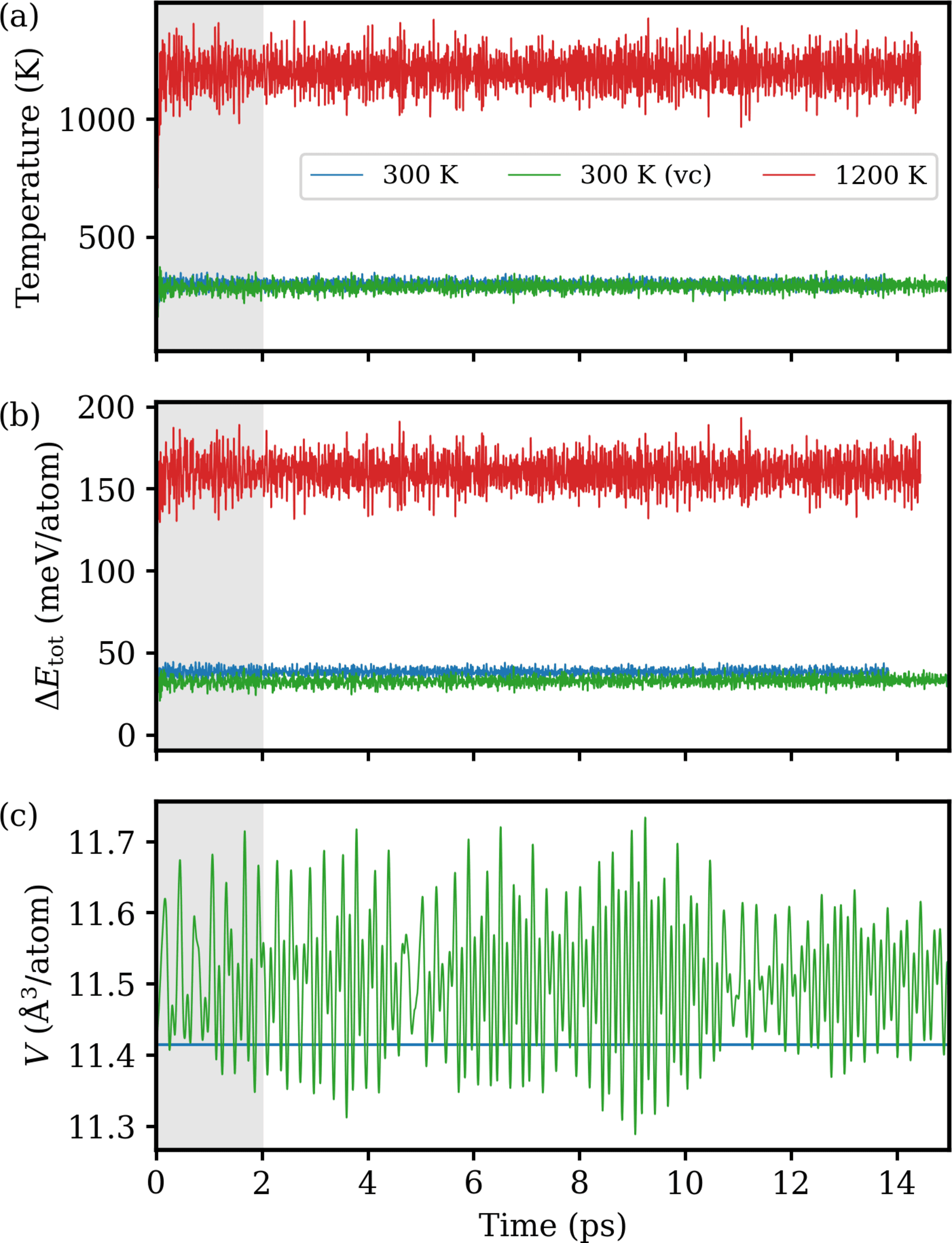}
\caption{Temperature (a), total energy per atom relative to the first step (b), and volume per atom (c) during molecular dynamics of $P4_12_12$-B$_2$P: fixed cell at 300~K (blue) and 1200~K (red), and variable cell at 300~K (green). The shaded region marks the 2~ps discarded as equilibration.}
\label{fig:md_thermo}
\end{figure}

\begin{figure}[htbp]
\centering
\includegraphics[width=0.8\textwidth]{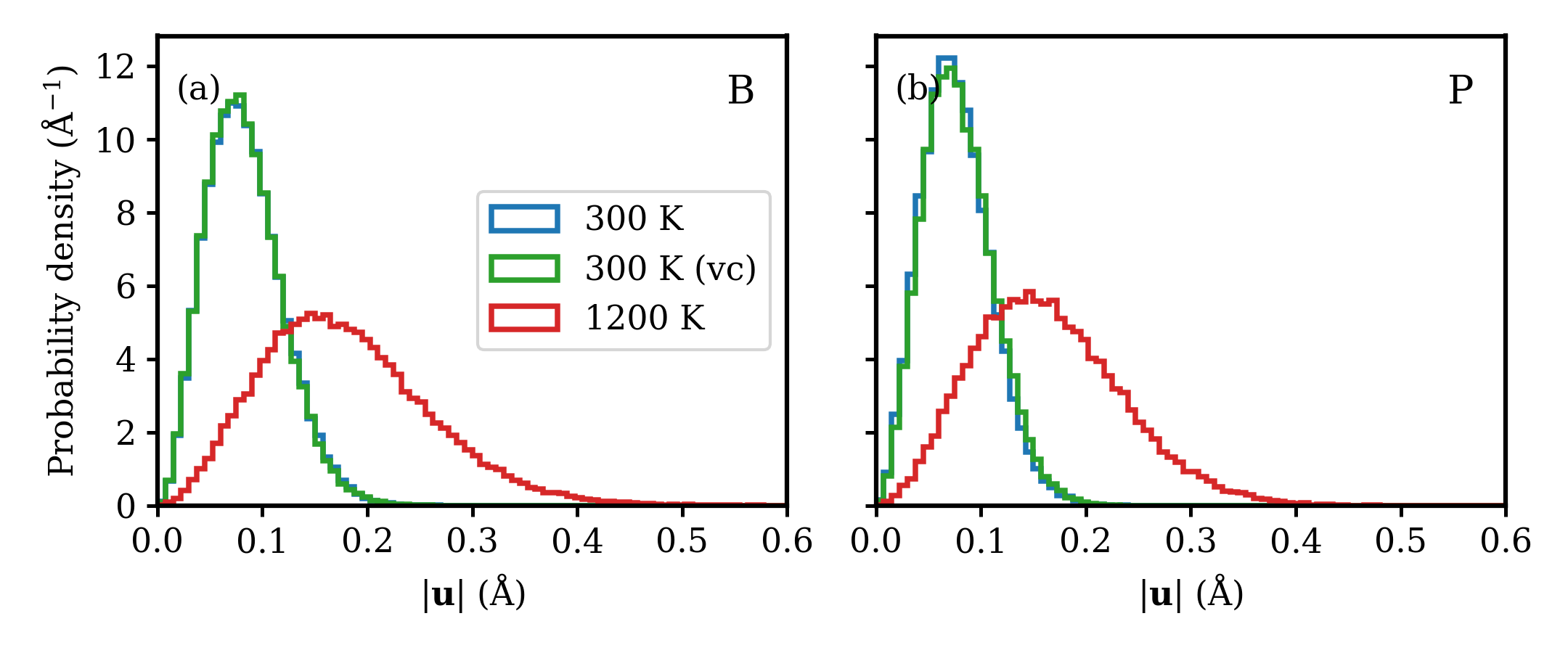}
\caption{Distribution of atomic displacements from the time-averaged positions for B (a) and P (b) atoms at 300~K and 1200~K, accumulated over the production part of each trajectory: fixed cell at 300~K (blue) and 1200~K (red), and variable cell at 300~K (green).}
\label{fig:md_positions}
\end{figure}

Figure~\ref{fig:md_thermo} shows the temperature and total energy. After equilibration, the temperature fluctuates around $300\pm14$~K and $1200\pm62$~K, and the total energy shows no drift. In the vc-MD run,, the temperature is $291\pm18$~K, and the volume fluctuates around $11.50\pm0.08$~\AA $^3$ / atom, 0.8\% above the fixed-cell value of 11.41~\AA $^3$ / atom, without trend in time [Fig.~\ref{fig:md_thermo}(c)]. The average lattice parameters are $a=8.747$, $b=8.748$, and $c=14.433$~\AA{} for the $2\times2\times1$ cell, 2.4\% larger along $c$ and 0.8\% smaller along $a$ than the static cell. Because the MD uses lower cutoffs, $\Gamma$-point sampling, and larger smearing than the static relaxation, these changes reflect the different settings and should not be read as converged thermal-expansion coefficients. The cell remains tetragonal: the 95th percentiles of the relative difference between $a$ and $b$ and of the deviation of the cell angles from $90^\circ$ are 0.8\% and $0.8^\circ$. Figure~\ref{fig:md_positions} shows the distribution of atomic displacements $|\mathbf{u}|$ from the time-averaged positions. Both distributions remain single-peaked and bounded. The root-mean-square displacements are 0.091~\AA{} (B) and 0.084~\AA{} (P) at 300~K with fixed cell (0.091 and 0.086~\AA{} with variable cell), and 0.196~\AA{} (B) and 0.178~\AA{} (P) at 1200~K; 99\% of the displacements stay below 0.40~\AA{} at 1200~K, well below the shortest B--B distance of 1.70~\AA. No bond breaking, diffusion, or reconstruction occurs within the simulated time, so the chiral framework is thermally stable up to at least 1200~K on this time scale.

\section{Dynamical stability}

\begin{figure*}[htbp]
    \centering
    \begin{minipage}{0.45\textwidth}
        \centering
        \textbf{(a)}\\[-0.1em]
        \includegraphics[width=\linewidth]{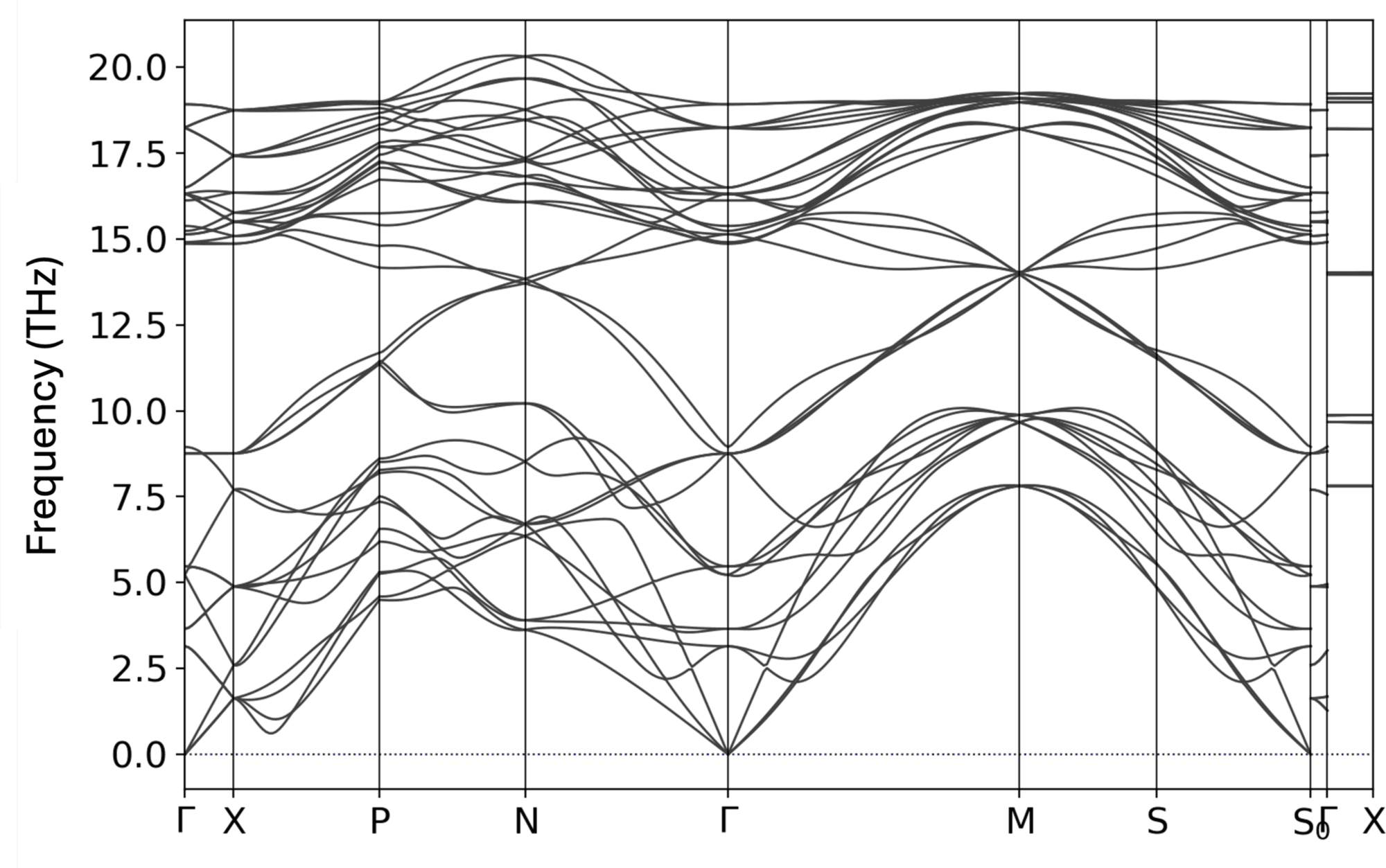}
    \end{minipage}\hfill
    \begin{minipage}{0.45\textwidth}
        \centering
        \textbf{(b)}\\[-0.1em]
        \includegraphics[width=\linewidth]{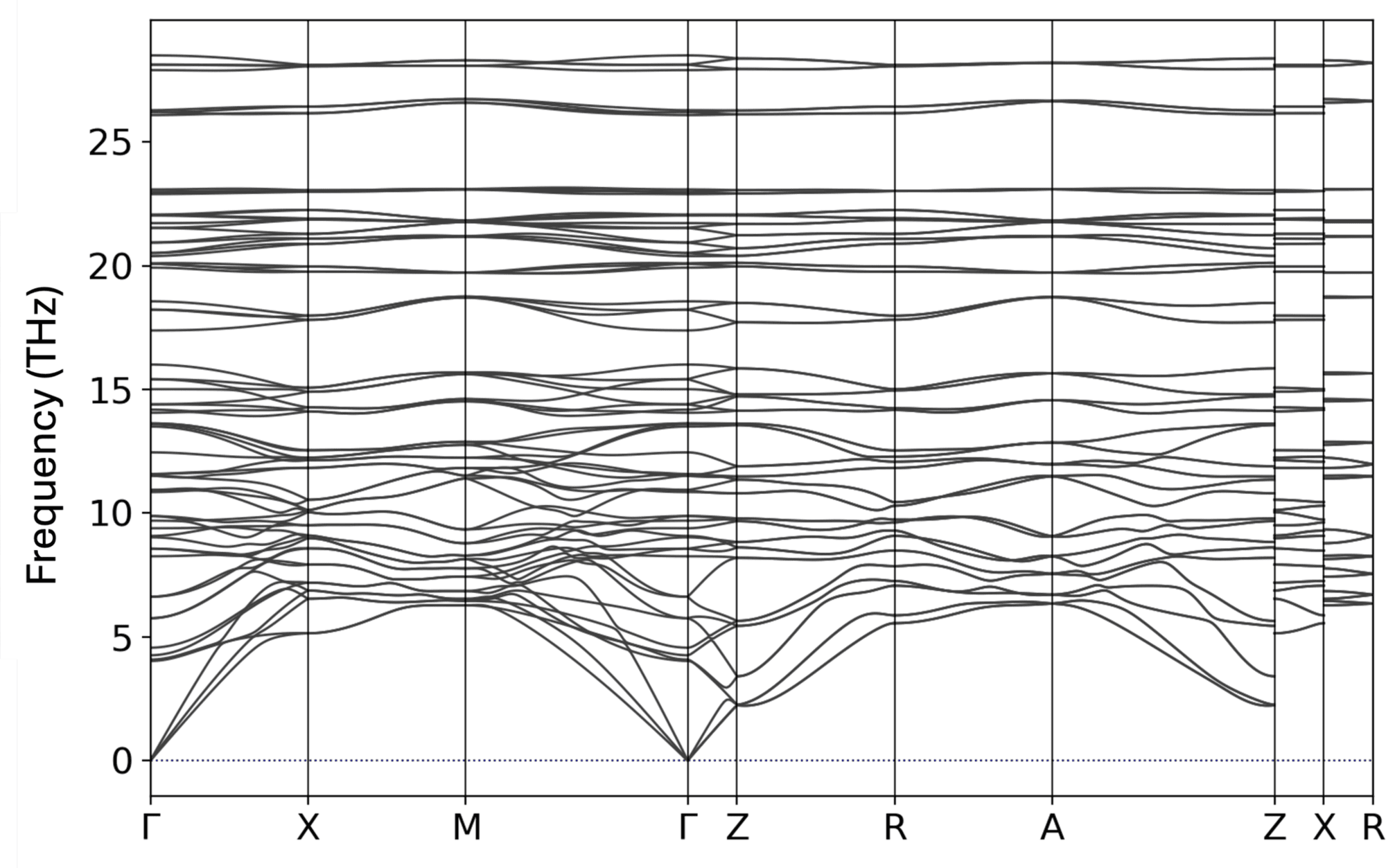}
    \end{minipage}

    \vspace{0.6em}

    \begin{minipage}{0.45\textwidth}
        \centering
        \textbf{(c)}\\[-0.1em]
        \includegraphics[width=\linewidth]{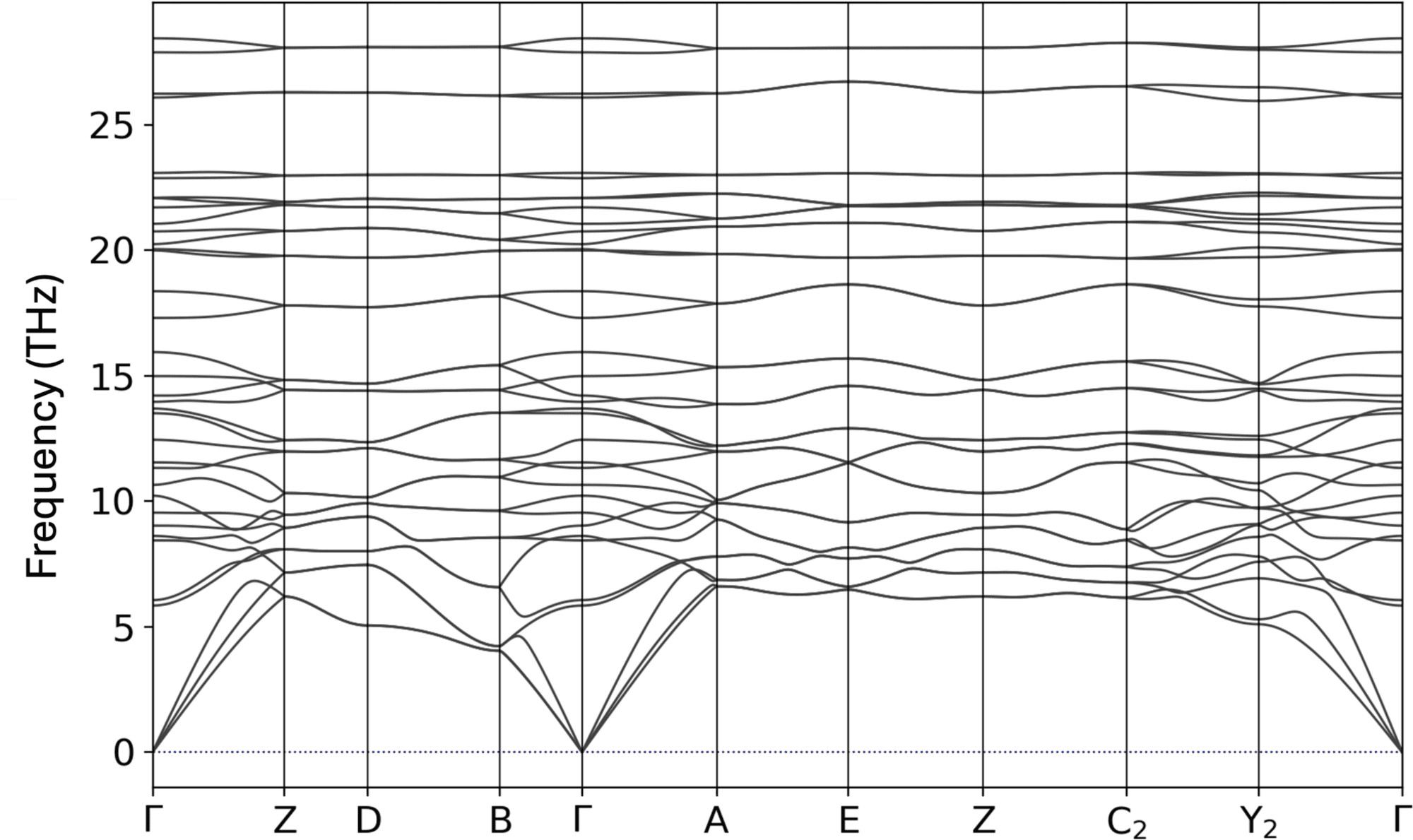}
    \end{minipage}
    \caption{Phonon dispersions of the bulk B$_2$P polymorphs at zero
    pressure, obtained using $2\times2\times2$ supercells:
    \textbf{(a)} $I4_1/amd$, \textbf{(b)} $P4_1 2_1 2$, and
    \textbf{(c)} $P2_1/c$. No imaginary phonon frequencies are observed
    along the sampled high-symmetry paths, supporting the dynamical
    stability of the three relaxed structures.}
    \label{fig:phonons}
\end{figure*}

The phonon dispersions in Fig.~\ref{fig:phonons} are calculated with
\textsc{phonopy} \cite{togo2023implementation} using $2\times2\times2$ supercells, and the
high-symmetry paths in reciprocal space are generated with SeeK-path \cite{hinuma2017band}.
No imaginary branches are observed along the sampled paths for any of
the three relaxed polymorphs. Within this sampling, the $I4_1/amd$,
$P4_1 2_1 2$, and $P2_1/c$ structures are therefore dynamically stable
at zero pressure.

\newpage

\section{Electronic structure}
\label{sec:SI_bands}

\begin{figure}[htbp]
    \centering
    \begin{minipage}{0.45\textwidth}
        \centering
        \textbf{(a)} \\
        \includegraphics[width=\linewidth]{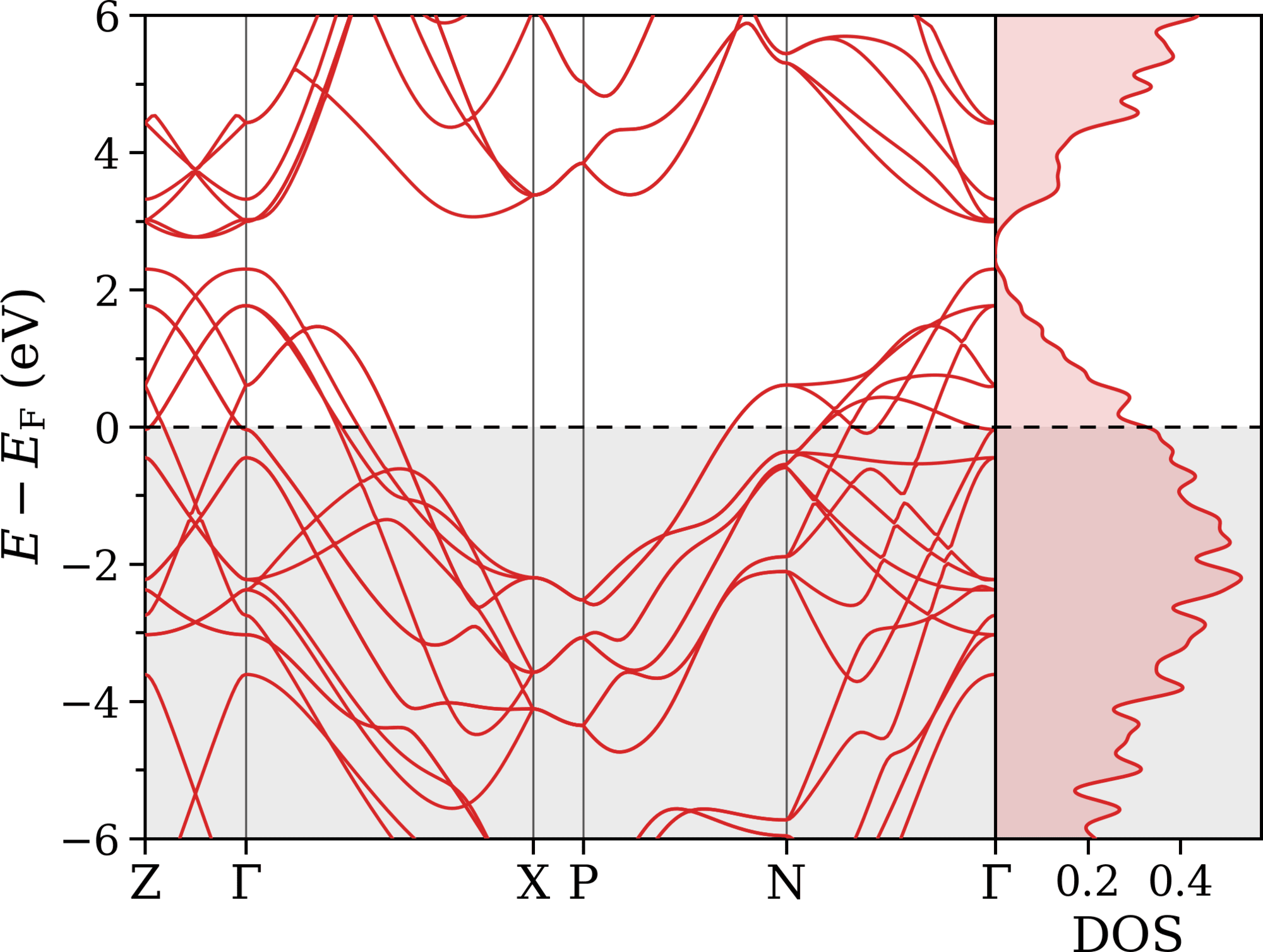}
    \end{minipage}%
    \\
    \begin{minipage}{0.45\textwidth}
        \centering
        \textbf{(b)} \\
        \includegraphics[width=\linewidth]{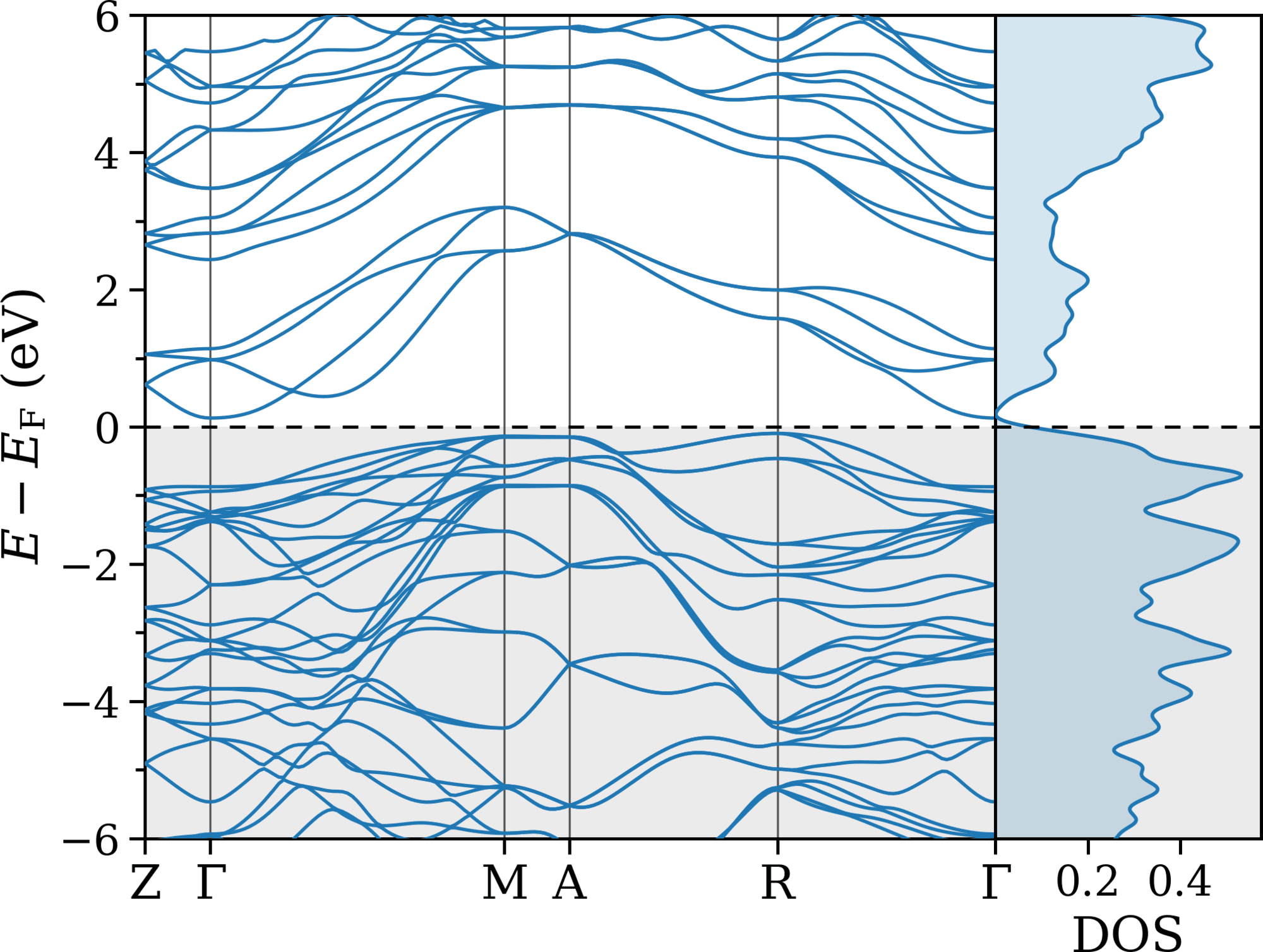}
    \end{minipage}%
        \\
    \begin{minipage}{0.45\textwidth}
        \centering
        \textbf{(c)} \\
        \includegraphics[width=\linewidth]{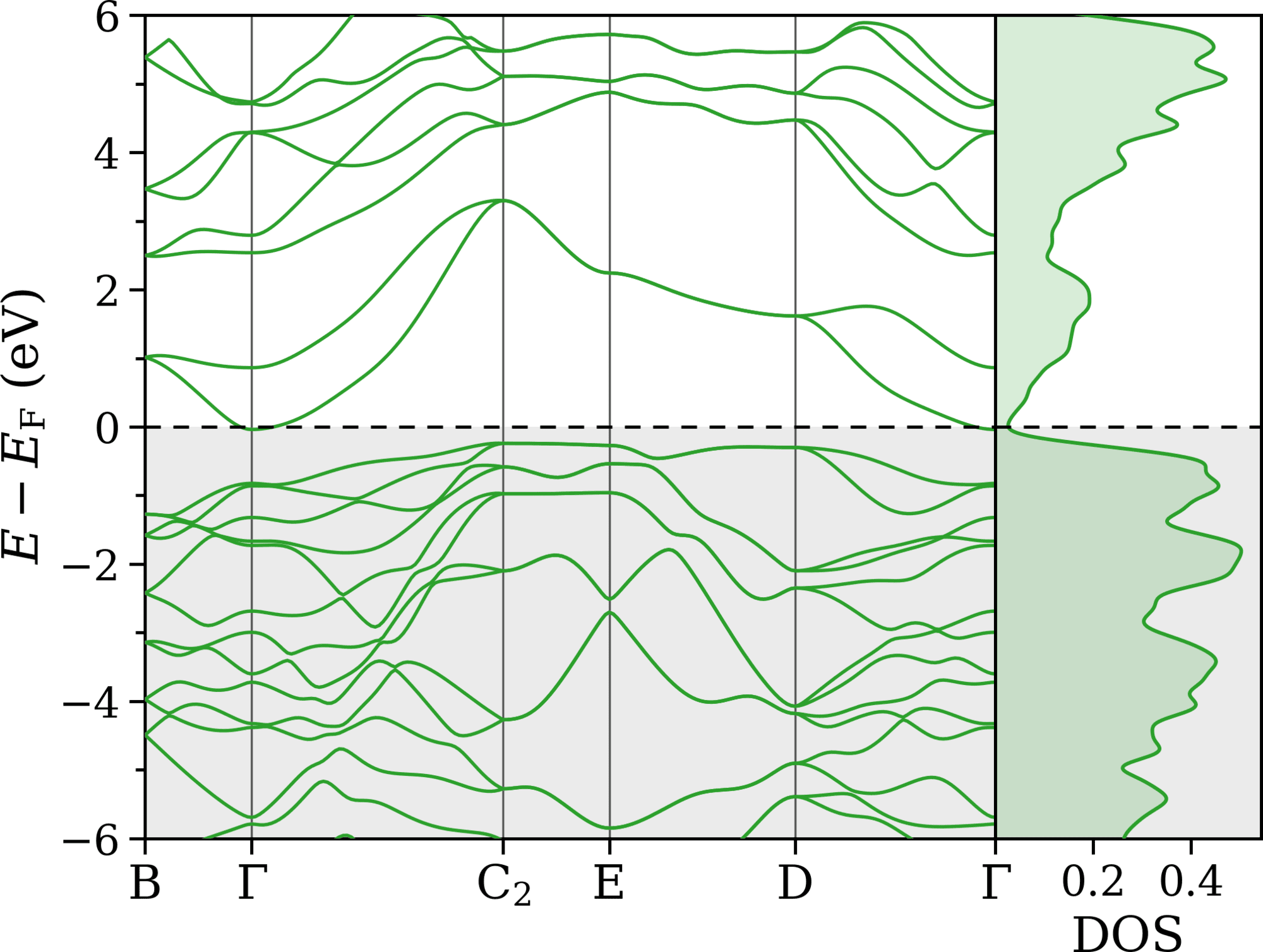}
    \end{minipage}
    \caption{Electronic band structures and densities of states (DOS) of the bulk B$_2$P polymorphs at zero pressure.
    \textbf{(a)} Metallic $I4_1/amd$ phase.
    \textbf{(b)} Semiconducting chiral $P4_1 2_1 2$ phase.
    \textbf{(c)} Semiconducting centrosymmetric $P2_1/c$ phase.
    All energies are referenced to the Fermi level, $E_{\mathrm{F}}=0$~eV, indicated by the horizontal dashed line.}
    \label{fig:bands_dos}
\end{figure}

Figure~\ref{fig:bands_dos} shows the PBE band structure and densities of states of the three polymorphs at zero pressure. The $I4_1/amd$ phase is metallic, with several bands crossing the Fermi level. The two penta-derived polymorphs are semiconductors with comparable gaps: $P4_12_12$ has an indirect gap of 0.129~eV and a minimum direct gap of 0.954~eV at $\Gamma$, and $P2_1/c$ has an indirect gap of 0.25~eV and a direct gap of about 0.9~eV at $\Gamma$.

Table~\ref{tab:S3}(a) compares the PBE and HSE06 gaps of the chiral phase. With both functionals, the conduction-band minimum lies at $\Gamma$ and the valence-band maximum at the general point $\mathbf{k}=(5/12,-1/12,0)$, off the high-symmetry path. Table~\ref{tab:S3}(b) collects the second-order responses for the uncorrected and scissor-corrected spectra.

\begin{table*}[htbp]
\centering
\caption{Electronic and second-order optical quantities of chiral
$P4_12_12$-B$_2$P (B$_{16}$P$_8$ cell, PBE equilibrium geometry, 800~eV cutoff).
(a) Band gaps from PBE and HSE06; in both cases the CBM lies at $\Gamma$ and
the VBM at $\mathbf{k}=(5/12,-1/12,0)$. (b) Second-order responses computed from
PBE eigenstates, without correction and with scissor shifts equal to the
HSE06 correction of the indirect gap ($\Delta_{\mathrm{ind}}=0.395$~eV) and of
the direct gap at $\Gamma$ ($\Delta_{\mathrm{dir}}=0.480$~eV, used in the main
text). Peak positions are given in parentheses as photon energies
$\hbar\omega$ (eV). In the scissor-corrected shift-current spectra, the largest
of the 16 components forbidden by 422 is 0.077~$\mu$A/V$^2$.}
\label{tab:S3}
\begin{ruledtabular}
\begin{tabular}{lccc}
\multicolumn{4}{l}{(a) Band gaps (eV)} \\
Quantity & PBE & HSE06 & HSE06 $-$ PBE \\
\hline
Fundamental indirect gap $E_g^{\mathrm{ind}}$ & 0.1289 & 0.5234 & 0.3945 \\
Indirect gap along the high-symmetry path & 0.1399 & 0.5248 & 0.3849 \\
Minimum direct gap $E_g^{\mathrm{dir}}$ at $\Gamma$ & 0.9544 & 1.4346 & 0.4802 \\
Valence-band dispersion $E_{\mathrm{VBM}}-E_{v}(\Gamma)$ & 0.8255 & 0.9112 & 0.0857 \\
Mean direct gap over the BZ, $\langle E_{cv}\rangle_{\mathrm{BZ}}$ & 1.5565 & 2.1380 & 0.5815 \\
\end{tabular}
\end{ruledtabular}

\vspace{1em}

\begin{ruledtabular}
\begin{tabular}{lccc}
\multicolumn{4}{l}{(b) Second-order optical response} \\
Quantity & PBE & PBE$+\Delta_{\mathrm{ind}}$ & PBE$+\Delta_{\mathrm{dir}}$ \\
\hline
\multicolumn{4}{l}{Second-harmonic generation (length gauge, $\eta=0.05$~eV)} \\
Static value $|\chi^{(2)}_{xyz}(0)|$ (pm/V) & 6.23 & 4.07 &  3.75 \\
First peak $|\chi^{(2)}_{xyz}|$ (pm/V) & 792.88 (1.08) & 557.57 (1.29) &  509.62 (1.33) \\
Second peak $|\chi^{(2)}_{xyz}|$ (pm/V) & 541.86 (1.93) & 530.13 (2.20) &  527.19 (2.25) \\
Max.\ asymmetry $\bigl||\chi^{(2)}_{xyz}|-|\chi^{(2)}_{yxz}|\bigr|$ (pm/V) & $<0.10$ & 0.086 &  0.004 \\
\hline
\multicolumn{4}{l}{Shift current (regularized, energy tolerance 1~meV)} \\
First extremum $\sigma^{(2)}_{xyz}$ ($\mu$A/V$^2$) & $-25.26$ (1.39) & $-25.27$ (1.79) &  $-25.26$ (1.87) \\
Second extremum $\sigma^{(2)}_{xyz}$ ($\mu$A/V$^2$) & $+10.20$ (1.77) & $+10.19$ (2.16) &  $+10.19$ (2.25) \\
Third extremum $\sigma^{(2)}_{xyz}$ ($\mu$A/V$^2$) & $-20.61$ (2.90) & $-20.61$ (3.30) &  $-20.61$ (3.38) \\
Fourth extremum $\sigma^{(2)}_{xyz}$ ($\mu$A/V$^2$) & $+11.53$ (4.32) & $+11.53$ (4.71) &  $+11.53$ (4.80) \\
Max.\ $|\sigma^{(2)}_{xyz}+\sigma^{(2)}_{yxz}|$ ($\mu$A/V$^2$) & 0.0771 & 0.0771 &  0.0771 \\
\end{tabular}
\end{ruledtabular}
\end{table*}

\newpage 

\section{Second-order response: formalism and numerical checks}
\label{sec:SI_nlo}

The elements of the interband position matrix are $r^\alpha_{nm} = \hbar p^\alpha_{nm} / (i m_0 \varepsilon_{nm})$, in terms of the momentum matrix elements $p^\alpha_{nm}$ and the mass of the free-electron $m_0$. Their generalized covariant derivatives
\begin{equation}
r_{nm;\alpha}^{\beta}
=\frac{\hbar}{\varepsilon_{nm}}
\left(r_{nm}^{\alpha}\Delta_{mn}^{\beta}+r_{nm}^{\beta}\Delta_{mn}^{\alpha}\right)
+\frac{i}{\varepsilon_{nm}}\sum_{l\neq n,m}
\left(\varepsilon_{lm} r_{nl}^{\alpha} r_{lm}^{\beta}-\varepsilon_{nl} r_{nl}^{\beta} r_{lm}^{\alpha}\right),
\label{eq:rgen}
\end{equation}
with $\Delta^\alpha_{mn} \equiv (p^\alpha_{mm} - p^\alpha_{nn}) / m_0$ the intraband group-velocity difference between bands $m$ and $n$.
\\

The Glass coefficient is the ratio of the shift-current density to the absorbed power density, $G=J/(\alpha I)$, where $\alpha$ is the absorption coefficient and $I$ the light intensity. For light polarized at $45^\circ$ in the $yz$ plane, which drives the current along $x$, it reads
\begin{equation}
G_{45^\circ}(\omega)=\frac{\sigma^{(2)}_{xyz}(0;\omega,-\omega)}{\varepsilon_0\,\omega\,[\varepsilon_2^{xx}(\omega)+\varepsilon_2^{zz}(\omega)]}.
\label{eq:glass}
\end{equation}

The computed shift-current tensor satisfies $\sigma^{(2)}_{xyz}=-\sigma^{(2)}_{yxz}$ without any a posteriori symmetrization: the largest deviation from exact antisymmetry is 0.077~$\mu$A/V$^2$, and the largest of the 16 components forbidden by 422 is 0.077~$\mu$A/V$^2$, both 0.3\% of the peak response. Because the $\Gamma$-centered mesh is invariant under the eight operations of 422, the forbidden components cancel pairwise between $\mathbf{k}$ and $R\mathbf{k}$, and this residual measures only the numerical accuracy of the calculation. For SHG, the moduli of $\chi^{(2)}_{xyz}$ and $\chi^{(2)}_{yxz}$ agree within 0.004~pm/V throughout the spectrum. Compared with the uncorrected PBE spectrum, the scissor reduces the first SHG maximum by 36\% (from 793 to 510~pm/V) and shifts it by 0.25~eV, close to $\Delta/2$, as expected for a $2\omega$ resonance; the maximum near 2.2~eV is reduced by only 3\%. With the indirect-gap correction ($\Delta=0.39$~eV), the first maximum is 558~pm/V at 1.29~eV (Table~\ref{tab:S3}).
\\

The circular photogalvanic effect (CPGE) is an injection current: circularly polarized light populates the bands asymmetrically in $\mathbf{k}$, and the current grows at a rate
\begin{equation}
\frac{dJ_a}{dt}=\beta_{ab}(\omega)\,\big[i\,\mathbf{E}(\omega)\times\mathbf{E}^*(\omega)\big]_b,
\label{eq:cpge}
 \end{equation}
until it saturates at $J_a=\tau\,dJ_a/dt$, with $\tau$ the 
momentum relaxation time \cite{sipe2000second}.
The vector $i\mathbf{E}\times\mathbf{E}^*$ is real,   reverses with the helicity of light, and vanishes for linear polarization. For degenerate bands, the sum in Eq.~(\ref{eq:beta}) is evaluated as a trace over each degenerate subspace (energy tolerance 1~meV), which makes it independent of the choice of basis within the subspace.
\\

\begin{figure*}[htbp]
\centering
\includegraphics[width=0.5\textwidth]{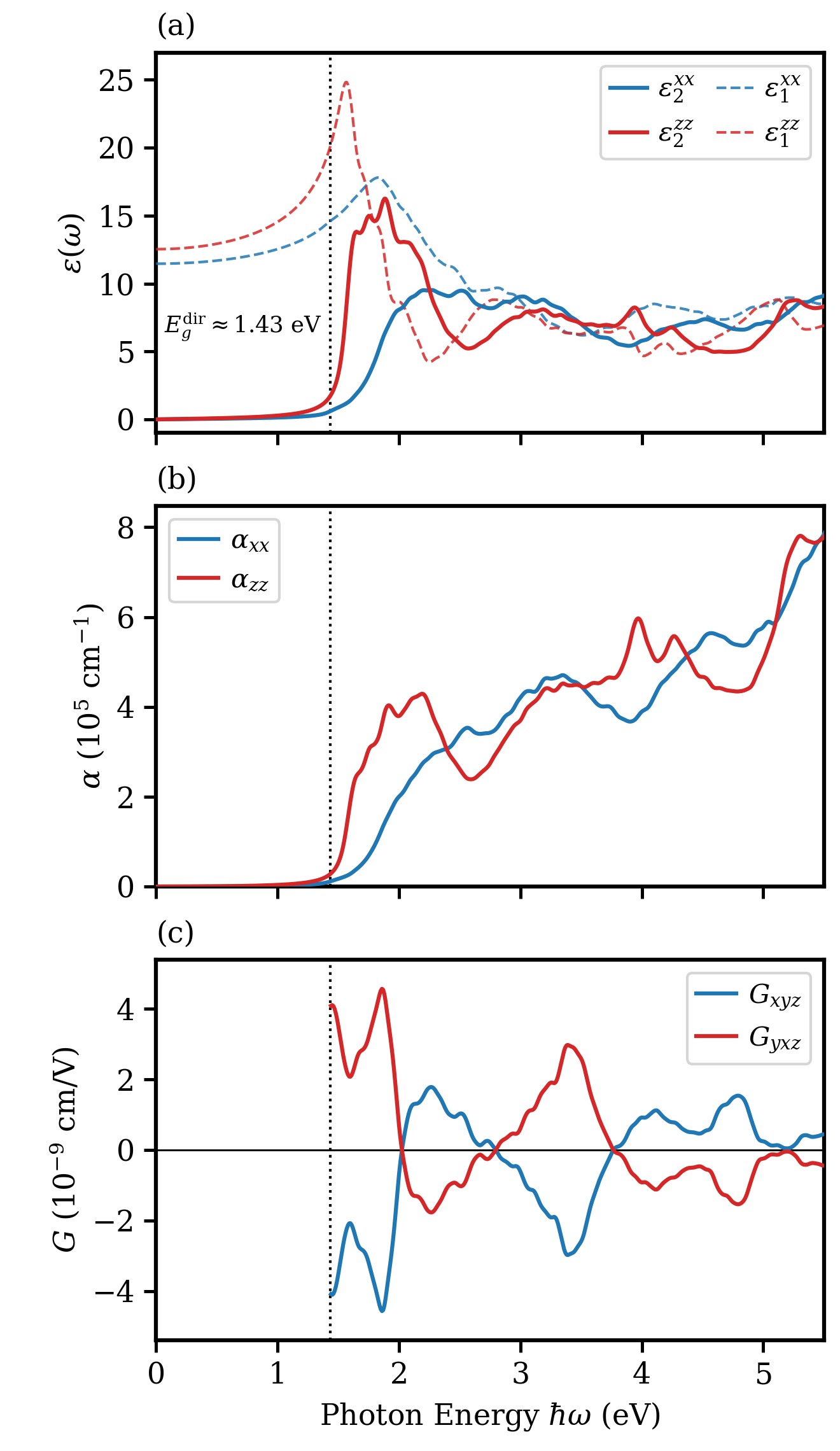}
\caption{Linear and second order optical response of $P4_12_12$-B$_2$P (PBE eigenstates with $\Delta_{\mathrm{dir}}=0.480$~eV, $\eta=0.05$~eV). (a) Imaginary (solid) and real (dashed) parts of the dielectric tensor, $\varepsilon^{xx}=\varepsilon^{yy}$ and $\varepsilon^{zz}$, evaluated in the length gauge with the same matrix elements as the second-order responses. (b) Absorption coefficients $\alpha_{xx}$ and $\alpha_{zz}$. (c) Glass coefficient of the shift current per absorbed power for light polarized at $45^\circ$, Eq.~(\ref{eq:glass}), computed from $\sigma^{(2)}_{xyz}$ and from $\sigma^{(2)}_{yxz}=-\sigma^{(2)}_{xyz}$. It is shown only above the direct gap, because below it $\varepsilon_2\to0$ and the ratio is undefined; the maximum is $4.57\times10^{-9}$~cm/V at 1.86~eV. }

\label{fig:glass_cpge}
\end{figure*}

Figure~\ref{fig:glass_cpge} summarizes the linear and second-order optical response, computed with the same matrix elements and scissor.
The dielectric tensor is uniaxial, with static values $\varepsilon_1^{xx}(0)=11.46$ and $\varepsilon_1^{zz}(0)=12.53$, which give a positive birefringence $n_\parallel-n_\perp=0.155$. Above the direct gap $\varepsilon_2^{zz}$ rises faster than $\varepsilon_2^{xx}$, so light polarized along $c$ is absorbed more strongly near the edge: at 1.86~eV, $\alpha_{zz}=3.7\times10^{5}$~cm$^{-1}$ and $\alpha_{xx}=1.3\times10^{5}$~cm$^{-1}$.

The Glass coefficient follows the sign changes of $\sigma^{(2)}_{xyz}$, and its magnitude reaches $4.57\times10^{-9}$~cm/V at 1.86~eV and $2.91\times10^{-9}$~cm/V at 3.37~eV. Because the two field components are absorbed differently, the polarization angle that maximizes $G$ is not $45^\circ$: at 1.86~eV it lies $31.2^\circ$ from the $y$ axis, and $G$ rises to $5.15\times10^{-9}$~cm/V. These values refer to the absorbed power; Referring to the incident power on an uncoated surface, they are reduced by the reflectance, about 0.42 at 1.86~eV.


 \begin{figure}[htbp]
    \centering
    \includegraphics[width=0.6\textwidth]{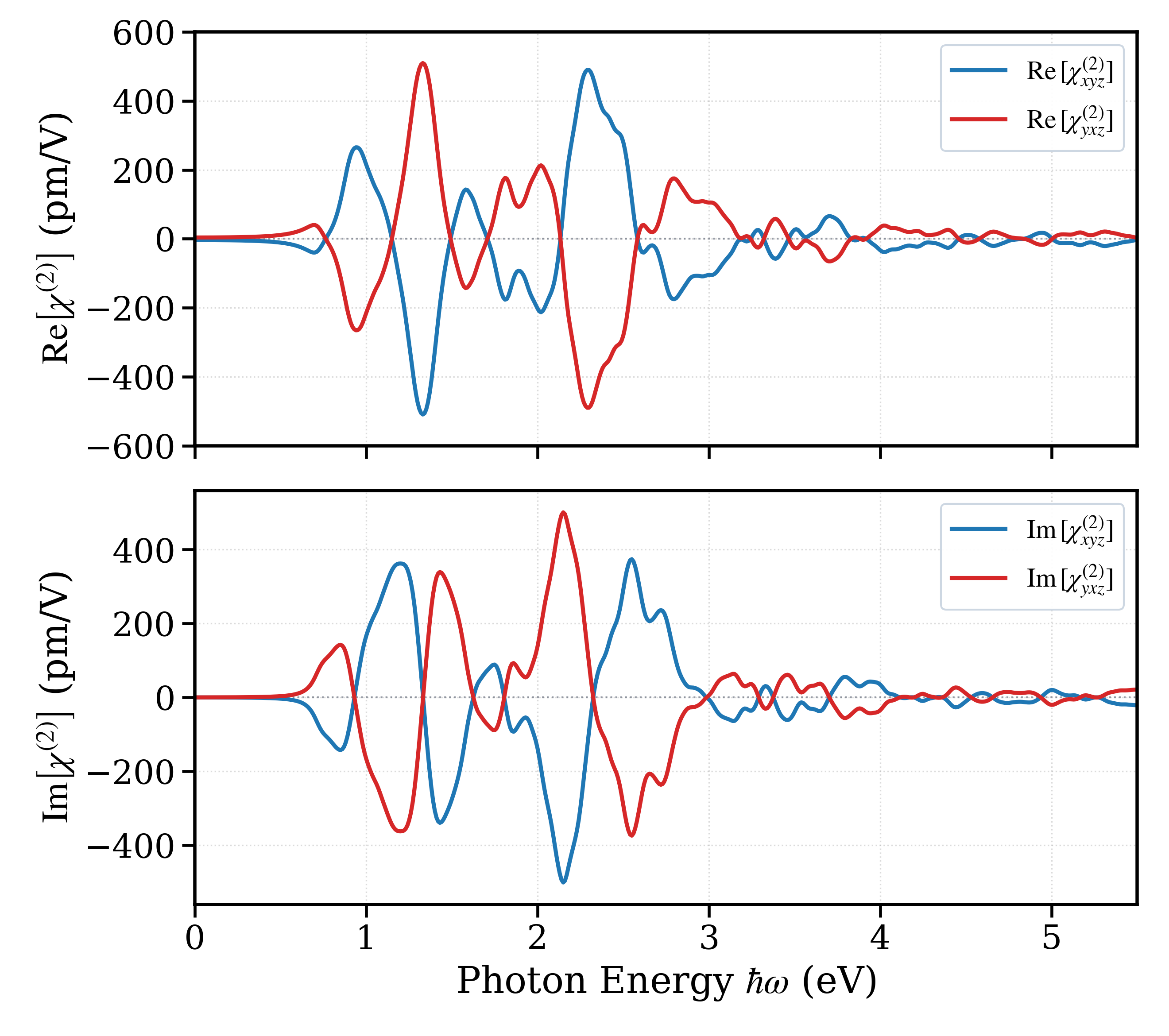}
    \caption{Real and imaginary parts of the SHG susceptibility of the chiral penta $P4_1 2_1 2$ polymorph (PBE with scissor $\Delta=0.48$~eV, $\eta=0.05$~eV).}
    \label{fig:shg}
\end{figure}

\newpage
In the length gauge, the SHG susceptibility is the sum of a purely interband contribution and a mixed interband--intraband contribution \cite{sipe1993nonlinear,aversa1995nonlinear,hughes1996calculation},
\begin{align}
\chi^{(2e)}_{\gamma\alpha\beta}
&= C_0 \sum_{\mathbf{k}}\sum_{n\neq m\neq l}
\frac{\operatorname{Re}\!\left\{r_{nm}^{\gamma}\left(r_{ml}^{\alpha}r_{ln}^{\beta}+r_{ml}^{\beta}r_{ln}^{\alpha}\right)\right\}}
{2\left(\varepsilon_{ln}-\varepsilon_{ml}\right)}
\left(\frac{2f_{nm}}{2\hbar\omega-\varepsilon_{mn}}
-\frac{f_{nl}}{\hbar\omega-\varepsilon_{ln}}
+\frac{f_{ml}}{\hbar\omega-\varepsilon_{ml}}\right),
\label{eq:chi2e}\\
\chi^{(2i)}_{\gamma\alpha\beta}
&= -C_0 \sum_{\mathbf{k}}\sum_{n\neq m} f_{nm}
\Bigg[\frac{2\operatorname{Im}\!\left\{r_{nm}^{\gamma}\left(r_{mn;\beta}^{\alpha}+r_{mn;\alpha}^{\beta}\right)\right\}}
{\varepsilon_{mn}\left(2\hbar\omega-\varepsilon_{mn}\right)}
+\frac{\operatorname{Im}\!\left\{r_{mn}^{\alpha}r_{nm;\beta}^{\gamma}+r_{mn}^{\beta}r_{nm;\alpha}^{\gamma}\right\}}
{\varepsilon_{mn}\left(\hbar\omega-\varepsilon_{mn}\right)}
-\frac{\operatorname{Im}\!\left\{r_{mn}^{\alpha}r_{nm;\gamma}^{\beta}+r_{mn}^{\beta}r_{nm;\gamma}^{\alpha}\right\}}
{2\varepsilon_{mn}\left(\hbar\omega-\varepsilon_{mn}\right)}
\notag\\
&\qquad+\frac{\hbar\operatorname{Im}\!\left\{r_{nm}^{\gamma}\left(r_{mn}^{\alpha}\Delta_{mn}^{\beta}+r_{mn}^{\beta}\Delta_{mn}^{\alpha}\right)\right\}}
{\varepsilon_{mn}^{2}}
\left(\frac{1}{\hbar\omega-\varepsilon_{mn}}-\frac{4}{2\hbar\omega-\varepsilon_{mn}}\right)\Bigg],
\label{eq:chi2i}
\end{align}
where $C_0 = e^3 / (2 \varepsilon_0 V)$ in SI units, $V=N_k\Omega$ is the crystal volume, all transition energies are expressed in energy units, and the band sums exclude degenerate states.

\begin{table}[htbp]
\caption{Second-order response of $P4_12_12$-B$_2$P (PBE eigenstates with $\Delta_{\mathrm{dir}}=0.48$~eV, $\eta=0.05$~eV) at its spectral extrema; the SHG value at 1.17~eV corresponds to the Nd:YAG wavelength (1064~nm).}
\label{tab:nlo}
\begin{ruledtabular}
\begin{tabular}{lcc}
Property & $\hbar\omega$ (eV) & Value \\
\hline
Shift current $\sigma^{(2)}_{xyz}$ ($\mu$A/V$^2$) & 1.87 & $-25.3$ \\
 & 2.25 & $+10.2$ \\
 & 3.38 &  $-20.6$ \\
 &  4.80 &  $+11.5$ \\
\hline
 Glass coefficient $|G_{45^\circ}|$ ($10^{-9}$~cm/V) &  1.86 &  4.57 \\
 &  3.37 &  2.91 \\
\hline
 SHG $|\chi^{(2)}_{xyz}|$ (pm/V) &  1.17 &  357 \\
 &  1.33 &  510 \\
 &  2.25 &  527 \\
\hline
 CPGE $\beta_{zz}$ ($10^{9}$~A\,V$^{-2}$\,s$^{-1}$) &  1.99 &  $-5.68$ \\
 &  2.87 &  $+6.83$ \\
\end{tabular}
\end{ruledtabular}
\end{table}

\end{document}